\documentclass{imsart}
\RequirePackage{amsthm,amsmath,amsfonts,amssymb,mathtools}
\RequirePackage[authoryear]{natbib}
\RequirePackage{graphicx,booktabs,multirow,adjustbox,tabularx,array}
\RequirePackage{algorithm,algpseudocode,enumitem}
\RequirePackage[caption=false]{subfig}
\RequirePackage{xcolor}
\RequirePackage[margin=1in]{geometry}
\RequirePackage[colorlinks,citecolor=blue,urlcolor=blue]{hyperref}

\startlocaldefs

\theoremstyle{plain}
\newtheorem{theorem}{Theorem}
\newtheorem{corollary}{Corollary}[theorem]

\theoremstyle{definition}
\newtheorem{definition}{Definition}

\providecommand{\best}[1]{\textbf{#1}}

\providecommand{\trio}[3]{#1\kern.6pt$|$\kern.6pt#2\kern.6pt$|$\kern.6pt#3}

\newcommand{\R}{\mathbb R}
\newcommand{\E}{\operatorname E}
\newcommand{\Var}{\operatorname{Var}}
\newcommand{\Prb}{\operatorname{Pr}}
\newcommand{\MISE}{\operatorname{MISE}}
\newcommand{\supp}{\operatorname{supp}}
\newcommand{\Lip}{\operatorname{Lip}}
\newcommand{\diam}{\operatorname{diam}}
\newcommand{\dist}{\operatorname{dist}}
\newcommand{\diver}{\operatorname{div}}
\newcommand{\con}{\Subset}
\newcommand{\indic}{\mathbf 1}
\newcommand{\fS}{\widehat f^{S}_{h,k}}
\newcommand{\fAll}{\widehat f^{\mathrm{all}}_{S,h}}
\newcommand{\fOr}{\widehat f^{\mathrm{or}}_h}
\newcommand{\ddAll}{\widehat d^{\mathrm{all}}}

\newtheorem{apptheorem}{Theorem}[section]
\newtheorem{applemma}{Lemma}[section]
\newtheorem{appcorollary}{Corollary}[section]
\theoremstyle{definition}
\newtheorem*{remarkstar}{Remark}
\endlocaldefs

\begin{document}
\addtocontents{toc}{\protect\setcounter{tocdepth}{0}}
\begin{frontmatter}
\title{Reading the Court: A Nonparametric Framework for Testing and Localizing Differences in Shot Patterns}
\runtitle{Reading the Court}
\runauthor{Y. Yen, G. Hu and T. C. M. Lee}
\begin{aug}
\author[A]{\fnms{Yi-Syuan}~\snm{Yen}\ead[label=e1]{yyen@ucdavis.edu}}
\author[B]{\fnms{Guanyu}~\snm{Hu}\ead[label=e2]{huguanyu@msu.edu}}
\author[A]{\fnms{Thomas C. M.}~\snm{Lee}\ead[label=e3]{tcmlee@ucdavis.edu}}
\address[A]{Department of Statistics and Data Science, University of California, Davis\printead[presep={,\ }]{e1,e3}}
\address[B]{Department of Statistics and Probability, Michigan State University\printead[presep={,\ }]{e2}}
\end{aug}

\begin{abstract}
In modern basketball analytics, aggregate box-score metrics and predefined court zones routinely obscure where and how players' shooting patterns differ, limiting actionable insights for scouting, lineup construction, and player development. Addressing this requires a statistical framework that both tests whether two spatial point processes share the same underlying distribution and pinpoints where they diverge. We propose NESTS (Nonparametric Evidence-combining Spatial Test with Sharpened intensities), a unified testing and localization framework for comparing two spatial point processes. NESTS first estimates each intensity surface using our proposed Nearest-neighbor Sharpened Kernel Intensity Estimator (NSKIE), a bias-reduced nonparametric estimator. It then applies a permutation-based combination test that integrates complementary discrepancy measures, including the grey-scale Delta metric and a depth-based Kolmogorov-Smirnov statistic in polar coordinates, to capture distinct spatial variations. This framework offers two primary advantages: synthesizing complementary metrics yields higher statistical power than competing methods while maintaining Type I error control, and the discrepancy measures naturally produce interpretable visual maps localizing differences at a data-driven resolution. Simulation studies across diverse intensity surfaces confirm valid Type I error control and consistent power gains. Finally, an application to NBA shot-chart data demonstrates NESTS's ability to detect subtle shooting differences and identify the court regions where they are most pronounced.
\end{abstract}

\end{frontmatter}

\section{Introduction}
Quantitative analysis now plays a central role in professional sports, where increasingly detailed data have transformed the study of player performance, team strategy, and decision making \citep{kubatko2007starting,albert2017handbook}. Recent developments in high-resolution tracking and event data \citep{santos2022role,bassek2025integrated,yeung2025transformer,continuous_time_sports_network_2025,iwashita2026right,yamada2025two,nguyen2026bayesian,yamada2026stamp} have substantially expanded the range of questions that can be studied. Across many sports, optical tracking systems, sensor-based technologies, and manually or automatically coded event streams now record the locations, movements, and actions of athletes, teams, and game objects at fine spatial and temporal scales. These data capture not only what events occur, such as shots, passes, tackles, rebounds, or turnovers, but also the context in which they occur, including player positioning, movement speed, spacing, defensive pressure, and tactical structure. As a result, modern sports data increasingly combine spatial, temporal, and contextual information, making it possible to study how opportunities are created, how opponents respond, and how individual actions contribute to collective performance.
Basketball provides a leading example of this broader development. In the NBA, shot chart data record the location and outcome of each field goal attempt, offering detailed information on offensive behavior. These data have been widely used to study shot selection, spatial variation in shooting efficiency, and the ways in which teams may adjust training plans or defensive schemes. More recent player-tracking and event data further enrich this information by describing the movements of offensive and defensive players before, during, and after a shot attempt. Such data make it possible to examine not only where shots are taken, but also how they are created, how defenders influence shot quality, and how spacing, off-ball movement, screens, and passing sequences shape offensive opportunities. They also motivate more refined statistical questions. For example, one may ask whether a player’s made and missed shots arise from the same spatial mechanism, or whether shot attempts are concentrated in regions where shooting efficiency is relatively high. Addressing questions of this type requires statistical methods that can compare spatial patterns associated with different shot outcomes.
A substantial body of literature has examined basketball shot chart data from both modeling and exploratory perspectives \citep[see, e.g.,][]{brian06, miller2014factorized, shortridge2014creating, gomez2015analysis, ervculj2015basketball, jiao2019bayesian, hu2021bayesian, hu2020zero}. Much of this work has focused on estimating shot intensity surfaces, modeling shooting efficiency, or identifying latent player groupings based on spatial shooting profiles. More recent developments have broadened the methodological scope of this literature. For example, flexible tree-based methods have been used to study field goal attempt selection through Bayesian additive regression trees, with related advances improving the scalability of such smoothing procedures \citep{yee2024scalable,cao2025professional}. In addition, log-Gaussian Cox process models with spatially varying coefficients have been developed to characterize how covariate effects on shot attempts vary across the court \citep{cao2025influences}. Taken together, these studies have substantially advanced the modeling of basketball shot behavior. However, they remain focused primarily on estimation, representation, and prediction of spatial shooting patterns rather than on formal comparison of the spatial point processes underlying different shot outcomes.

Spatial point process methodology provides a natural framework for representing shot attempts as random events on the court \citep{diggle2013statistical}. More broadly, the spatial statistics literature offers a wide range of methods for studying first-order structure through intensity functions and second-order structure through pair correlation and related summaries \citep[see, e.g.,][]{illian2008statistical, diggle2013statistical, guan2006composite, guan2010weighted, baddeley2017local, geng2021bayesian, jiao2020heterogeneity}. In basketball applications, shot intensity surfaces have been used to characterize player shooting preferences \citep{miller2014factorized, yin2020bayesian}, to identify latent player groupings \citep{hu2021bayesian, yin2020analysis}, and to jointly study shot frequency and shot success through marked point process models \citep{jiao2019bayesian}. Despite these advances, formal testing procedures for comparing two spatial point processes remain much less developed. As a result, while existing methods can describe and model shot patterns effectively, they provide more limited tools for determining whether two observed shooting processes differ in a statistically meaningful way.

The limited development of testing methodology for spatial point processes reflects genuine technical difficulty rather than lack of interest. Hypothesis testing is inherently more challenging than estimation because a point process is an infinite-dimensional object, and differences between two processes may arise in multiple forms, including global differences in intensity, local departures within specific court regions, and differences in interaction structure. A useful test must therefore reduce complex spatial information to a statistic that is both sensitive to scientifically meaningful alternatives and computationally feasible. These difficulties are especially pronounced for shot chart data, where sample sizes vary across players, spatial patterns are highly heterogeneous, and the most important differences are often local rather than global. Two players, or two shot outcomes for the same player, may exhibit similar overall intensity patterns while differing substantially in strategically important regions such as the corner three or the mid-range elbow. Although descriptive methods may reveal such features visually, they do not provide formal inference on whether the observed discrepancies are statistically meaningful.

Recent work has begun to address this gap. A depth-based two-sample test for planar point patterns based on a two-dimensional Kolmogorov--Smirnov statistic was proposed \citep{qi2024made}. That approach applies statistical depth to polar-coordinate representations of shot locations in order to better capture center-outward structure. These developments show that formal inference for shot pattern data is possible, but they also highlight the current limits of the available methodology. In particular, there remains a need for testing procedures that are computationally efficient, sensitive to localized differences, and interpretable in basketball applications.

This article makes two interconnected contributions to statistical methodology and the application of spatial point processes to basketball analytics. From a methodological perspective, we develop a nonparametric framework for comparing spatial point processes that integrates computationally efficient intensity estimation, complementary discrepancy measures, and permutation-based hypothesis testing. From an applied perspective, we provide an interpretable approach for identifying spatial differences in basketball shooting patterns, with implications for evaluating player performance, understanding shot selection, and informing tactical decisions. Motivated by comparisons of made and missed field goal attempts, we propose NESTS (Nonparametric Evidence-combining Spatial Test with Sharpened intensities), a framework built on a computationally efficient, bias-reduced intensity estimator. Classical variable-bandwidth kernel estimators adapt smoothing locally through observation-specific bandwidths \citep{abramson1982bandwidth}, while diffusion-based smoothers preserve the study domain and avoid conventional edge correction \citep{baddeley2022diffusion}. Log-Gaussian Cox process models fitted using integrated nested Laplace approximation have also been applied to NBA shot data \citep{hu2021bayesian}. Building on this literature, we extend the data-sharpening kernel density estimator of \citet{choi1999miscellanea} by incorporating nearest-neighbor sharpening and a data-driven bandwidth selection procedure. This estimation strategy provides a flexible foundation for capturing heterogeneous and localized spatial patterns while maintaining computational efficiency.

Our primary methodological contribution is a nonparametric permutation-based combination test that integrates complementary measures of spatial discrepancy to improve sensitivity to different alternatives while controlling Type I error. Specifically, NESTS combines the grey-scale Delta metric \citep{baddeley}, originally developed for image comparison, with a depth-based Kolmogorov--Smirnov statistic constructed in polar coordinates. The Delta metric characterizes structural differences between estimated intensity surfaces, whereas the depth-based statistic captures complementary differences in the spatial distributions of observed point patterns. By combining these measures within a permutation testing framework, NESTS provides a unified approach for detecting spatial differences that may be difficult to identify using a single discrepancy measure. Beyond global hypothesis testing, the estimated intensity surfaces and associated discrepancy measures also facilitate visualization and localization of spatial differences. Thus, the proposed framework contributes both a formal inferential procedure and an interpretable representation of the spatial features underlying the detected discrepancies.

Our main application contribution is to extend basketball shot chart analysis beyond descriptive visualization toward formal statistical comparison and spatially informed interpretation of player shooting behavior. Existing approaches provide valuable summaries of shooting frequency and efficiency, but coaches and analysts are often interested not only in whether shooting patterns differ, but also in where those differences occur and how they may inform basketball decisions. By comparing the spatial distributions of made and missed field goal attempts, NESTS helps identify court regions that contribute most strongly to differences in shooting outcomes. For example, discrepancies concentrated near the basket may suggest differences associated with finishing performance or defensive pressure in the paint, whereas differences along the perimeter may provide insights into shooting tendencies, shot selection, or offensive spacing. More broadly, comparing shooting frequency and efficiency across court regions may help reveal areas that are frequently targeted despite relatively low shooting success, as well as regions in which players exhibit comparative strengths. These spatially resolved findings can support player evaluation, individualized training, tactical planning, and personnel decisions, providing practical insights that are not available from aggregate shooting percentages or global hypothesis tests alone.

In summary, this work advances spatial point process analysis by connecting nonparametric estimation, permutation-based inference, and interpretable spatial comparison within a unified framework. Methodologically, NESTS addresses the challenges of detecting complex and localized differences between spatial point processes through a combination of bias-reduced intensity estimation and complementary test statistics. From an application perspective, it provides a systematic approach for examining differences in basketball shooting patterns and translating spatial statistical evidence into interpretable insights for sports analytics. Although motivated by basketball, the proposed framework is applicable to other settings in which researchers seek to determine whether two spatial point processes differ and to identify the spatial regions in which those differences are most pronounced.

Sections \ref{data} and \ref{method} describe the motivating NBA dataset and
the proposed methodology, respectively. Sections \ref{sim} and \ref{nba}
report simulation results and empirical analyses, respectively, and
Section \ref{discussion} concludes with a discussion and possible extensions. The Appendix establishes the theoretical properties and computational efficiency of NSKIE (Appendices~\ref{app:sec1}--\ref{app:sec8}) and reports additional simulation results (Appendices~\ref{app:sec9}--\ref{app:sec11}). The code that reproduces all simulations and analyses, with a description of the NBA data, is available at \url{https://github.com/USERNAME/NESTS}.

\section{Motivating Data and Questions}\label{data}

\begin{figure}[tbp]
    \centering
    \includegraphics[width=0.5\linewidth]{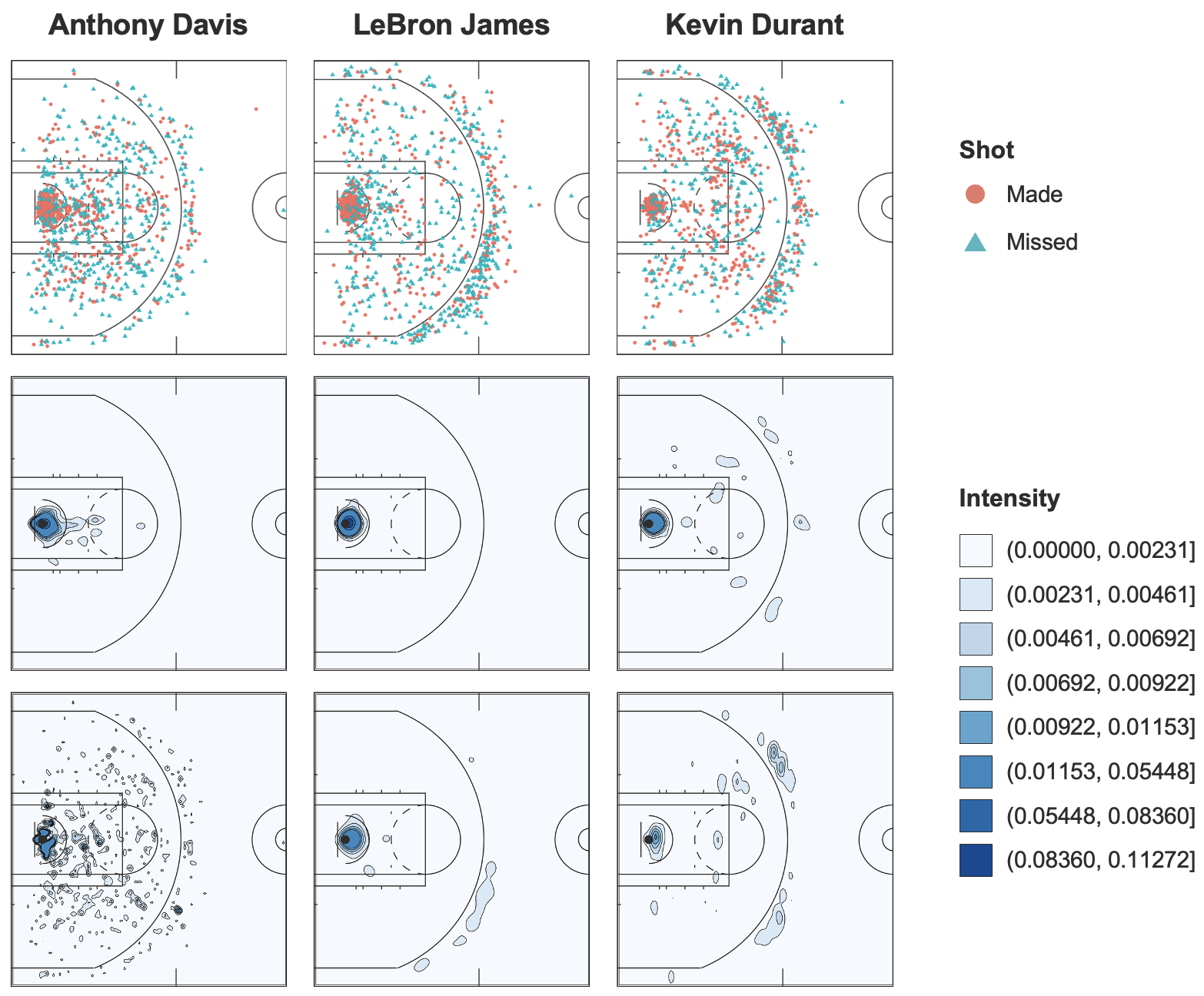}
    \caption{Spatial Point Patterns for Three Players in each column. The grid displays field goal attempts (top row), made shot intensity (middle row), and miss shot intensity (bottom row). Intensities are estimated by NSKIE.}
    \label{fig:data}
\end{figure}

NESTS is motivated by NBA shot-chart data from NBA Savant (\url{https://wcehoops.com/nba-savant}): shot records of 191 players in the 2017--2018 regular season. For the season comparison in Section~\ref{sec:q3}, the shot records of the 2016--2017 and 2017--2018 regular seasons were obtained from NBA Stats (\url{https://www.nba.com/stats}). Each field goal attempt is recorded by its location on the offensive half-court, $0 \leq x \leq 47$ feet and $-25 \leq y \leq 25$ feet, and a binary outcome indicating whether the shot was made or missed. The top row of Figure~\ref{fig:data} shows the field goal attempts of three players.

Where a player shoots from shapes decisions throughout a basketball organization. A front office weighing a trade needs to know whether a scorer's spatial profile fills a genuine roster need; a coach, which court regions a player converts efficiently and which are wasted possessions; an opposing scout, which areas to concede and which to contest; and a player development staff, whether a player's misses cluster in identifiable spots that practice time could target. In each case, the object of interest is not a single efficiency number but a spatial comparison between where a player makes and where he misses shots.

Practitioners currently answer these questions in one of two ways, each with a serious drawback. Overall field goal percentages discard location, and zone-level percentages impose conventional rather than data-driven boundaries (the restricted area, the paint, mid-range, corner three, above-the-break three): differences within a zone or across a boundary are averaged away, and testing each zone separately introduces a multiplicity problem that is rarely handled. Eyeballing raw shot charts offers no measure of uncertainty: made and missed attempts overlap heavily, shot volumes vary enormously from player to player, and an apparent cluster of misses may be nothing more than chance. Analysts therefore cannot tell a genuine spatial difference from noise, nor compare a high-volume star with a role player on a common footing.

The questions described above all reduce to a fundamental problem in modern
sports analytics: comparing the spatial point processes underlying shot
attempts. While aggregate box-score metrics and coarse shooting splits remain
ubiquitous in basketball evaluation, they routinely obscure the spatial
structure that drives tactical decision-making, roster construction, and
player development. We formulate four core questions here—each corresponding
to a high-stakes analytical task—and use them to organize both the
methodological development and the empirical analysis of this paper.

\begin{description}
\item[Q1 (Location-dependent success).]
Do a player's made and missed shots arise from the same spatial mechanism,
or is scoring efficiency genuinely location-dependent? If makes and misses
are spatially separated in a statistically detectable way, then overall
field goal percentage masks the specific regions where a player excels or
struggles. Identifying those high- and low-efficiency pockets is foundational
to sports analytics: it directly informs shot-selection optimization,
defensive coverage schemes, and targeted skill-development programs.

\item[Q2 (Player comparison).]
Do players who share a listed position generate made shots from similar
regions of the court, and can players with different positional labels or
public reputations exhibit nearly identical spatial profiles? Traditional
box-score summaries and nominal positions frequently fail to capture
functional similarity. Resolving this question is critical for modern
front-office and coaching workflows—including lineup construction, spacing
optimization, play design, and opponent scouting—where a player's true
spatial role matters far more than their listed position.

\item[Q3 (Player development).]
When a player's shooting performance improves from one season to the next,
does that gain reflect higher conversion efficiency from the same spots on
the floor, or a structural shift in where attempts are taken? Distinguishing
between mechanical improvement and shot-diet evolution is a central challenge
in player evaluation and longitudinal tracking. Because these two mechanisms
imply very different coaching interventions and contract-valuation
projections, aggregate season-to-season percentages are insufficient on
their own.

\item[Q4 (Localizing differences).]
Beyond a global yes-or-no testing decision, precisely where on the court do
two shot processes diverge? In applied sports analytics, an abstract global
verdict rarely translates into actionable strategy. Coaches, analysts, and
scouts require a court-level map pinpointing the regions where discrepancies
are most pronounced, resolved at a spatial scale governed by the data rather
than by arbitrary, conventional zone boundaries.
\end{description}

Figure~\ref{fig:data} illustrates these ideas for three players from different positions. The raw shot charts (top row) reveal broad differences in shooting behavior but are hard to interpret formally, because made and missed attempts often overlap and important discrepancies may be subtle. The NSKIE local intensity differences (second and third rows) show that made and missed shot patterns can differ in highly localized areas, such as near the rim, along the three-point line or in specific mid-range regions, information that managers, coaches and players can use for personnel evaluation, game planning and individual development. 

Together, Q1--Q4 define what a statistical method must offer to deliver actionable insights in sports analytics: (i) \emph{formal inference}, a hypothesis test with controlled Type~I error of whether two intensity surfaces genuinely differ, so that strategic decisions are not driven by small-sample noise; (ii) \emph{localization} of differences at a data-driven spatial resolution, without predefined court zones; (iii) \emph{robustness to sample size}, so that comparisons remain valid and fair across players with widely varying shot volumes; and (iv) \emph{interpretability}, through intuitive visual summaries that translate directly into basketball terms for coaches, analysts and players.

NESTS is designed to meet these requirements: it estimates the intensity surface of each shot process and formally tests whether the two surfaces differ, addressing (i) and (iii), and uses the grey-scale $\Delta$ metric to locate and visualize the largest discrepancies, addressing (ii) and (iv). Section~\ref{nba} revisits Q1--Q4 in turn.

\section{Methodology} \label{method}

\begin{figure}[tbp]
    \centering
    \subfloat[NESTS workflow\label{fig:workflow_a}]{%

    \includegraphics[width=0.615\linewidth,page=1]{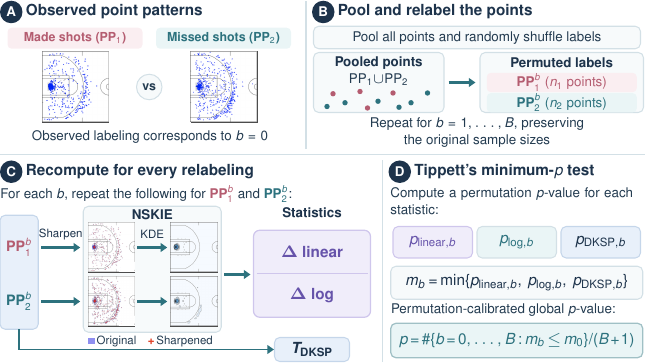}
    }%
    \hfill\vrule width 0.4pt\hfill%
    \subfloat[Visualize the differences\label{fig:workflow_b}]{%

        \includegraphics[width=0.365\linewidth,page=2]{plots/workflow_fig.pdf}
    }
    
    \caption{Workflow. (a) NESTS testing framework. (b) Visualization of differences in intensity maps. PP: point pattern. The example uses LeBron James' made and missed shot charts.}
    \label{fig:workflow}
\end{figure}

Figure \ref{fig:workflow_a} outlines NESTS, which tests the null hypothesis that two observed spatial point patterns arise from identical underlying spatial point processes. Its three components are the Nearest-Neighbor Sharpened Kernel Intensity Estimator (NSKIE), the grey-scale Delta metric $\Delta_g$, and a nonparametric combination permutation test that combines two grey-scale Delta statistics with the depth-based Kolmogorov--Smirnov statistic. Figure \ref{fig:workflow_b} shows how to use NSKIE and $\Delta_g$ to visualize local differences between the processes. The following subsections describe each component and establish the framework's mathematical foundations.

\subsection{Spatial Point Pattern}

Field goal attempts on an NBA half-court form a spatial point pattern
$\mathbf{s}=\{s_1,\ldots,s_n\}$, where $s_i=(x_i,y_i)'$ and
$W\subset\mathbb{R}^2$ is the bounded observation window. An inhomogeneous
Poisson process (IPP) models the random shot count and locations through an
intensity function $\lambda$ that can vary across the court.

To focus on relative shot selection, we condition on the observed shot count
$n$, since shot volume can be influenced by playing time and team role.
Conditional on $n$, the shot locations are independent draws from the density
\[
f(u)=\frac{\lambda(u)}{\int_W \lambda(v)\,\mathrm{d}v}, \qquad u\in W.
\]
Section \ref{NSKIE} develops robust methods for estimating and comparing intensity surfaces.

\subsection{Nearest-neighbor Sharpened Kernel Intensity Estimator (NSKIE)} \label{NSKIE}

Detecting localized spatial differences and testing reliably between point processes require an intensity estimator with low bias and low computational cost. The kernel intensity estimator (KIE) suits the spatially complex NBA data because it needs no parametric assumptions and applies to many types of point processes. However, KIE underestimates peak intensities, a serious limitation for NBA data, which have sharp gradients along the three-point line and near the restricted area. We therefore introduce NSKIE, a modification of KIE that reduces bias while keeping its flexibility and efficiency. Unless otherwise specified, this section estimates the normalized intensity function $f$, which satisfies $\int_W f(u)\,du=1$.

The classic KIE has the form
$$
\hat{f}(x) = \frac{1}{n} \sum_{i=1}^{n} K_{H}(x, X_{i}), \quad \text{where } K_{H}(x, X_{i}) = |H|^{-1/2} K\{H^{-1/2}(x - X_{i})\}.
$$
With the bandwidth matrix $H = \operatorname{diag}(h^{2}, h^{2})$, \citet{WJ} show that $\operatorname{Bias}(\hat{f}) = O(h^{2})$ and $\operatorname{Var}(\hat{f}) = O\{(nh^{2})^{-1}\}$. One source of this bias is that the KIE underestimates local maxima and overestimates local minima of $f$.

Our proposed NSKIE generalizes the sharpened KIE of \citet{choi1999miscellanea}: instead of using all data points in the sharpening step, it uses only the $k$ nearest points.

\begin{definition}[Nearest-neighbor Sharpened Kernel Intensity Estimator]
Let $H=h^2I_2$ and $H_s=h_s^2I_2$, where
$h_s=h/\sqrt{2}$ and $I_2$ is the $2\times2$
identity matrix. 

The nearest-neighbor sharpened kernel intensity
estimator (NSKIE) is
\[
\hat{f}_{ns}
=\frac{1}{n}\sum_{i=1}^{n}
K_H\{x,\hat\psi_{nn}(X_i)\},
\]
where
\[
\hat\psi_{nn}(x)
=x+
\frac{
\sum_{j=1}^{k}(X_{(j)}-x)
K_{H_s}(x,X_{(j)})
}{
\sum_{j=1}^{k}K_{H_s}(x,X_{(j)})
}.
\]
Here, $X_{(j)}$ denotes the $j$th nearest
observation to $x$ in Euclidean distance.
For $k=n$, NSKIE reduces to the full-data
sharpened kernel estimator of
\citet{choi1999miscellanea}.
\end{definition}

\begin{theorem}[Bias, variance, and MISE]\label{thm:main}
Under the regularity conditions (A1)--(A5) of Appendix~\ref{app:sec1}, for every fixed closed rectangle $D$ in the interior of the whole region, the following statements give, respectively, the fourth-order bias expansion, the uniform pointwise variance bound, and the MISE upper bound:
\begin{align}
\sup_{x\in D}|\E\hat{f}_{ns}(x)-f(x)-h^4B_f(x)|&=o(h^4),\tag{3}\label{eq:bias}\\
\sup_{x\in D}\Var\{\hat{f}_{ns}(x)\}&=O\big((nh^2)^{-1}\big),\tag{4}\label{eq:variance}\\
\MISE_D(\hat{f}_{ns})&\le C_D\left(h^8+\frac1{nh^2}+\frac1{n^2h^6}\right).\tag{5}\label{eq:mise}
\end{align}
Here $f_i=\partial_i f$, and $C_D$ denotes a finite positive constant that may depend on $f$. The fourth-order bias coefficient in (3) is
\begin{equation}\label{eq:Bf}
B_f(x)=-\frac14\Delta^2 f(x)+\frac18\nabla\cdot\left\{\frac{\Delta f(x)}{f(x)}\nabla f(x)\right\}
+\frac18\sum_{i,j=1}^{2}\partial_{ij}\left\{\frac{f_i(x)f_j(x)}{f(x)}\right\}.\tag{6}
\end{equation}
\end{theorem}

\begin{corollary}[Asymptotic improvement over an optimized conventional KDE]\label{cor:kde}
In addition to (A1)--(A5), assume
\begin{equation}\label{eq:kde-cond}
\int_D\{\Delta f(x)\}^2\,dx>0.\tag{7}
\end{equation}
For $\widehat f^K_a(x)=n^{-1}\sum_i K_a(x-X_i)$ and a deterministic bandwidth $a\to0$, $na^2\to\infty$,
\begin{equation}\label{eq:kde-mise}
\MISE_D(\widehat f^K_a)=\frac{a^4}{4}\int_D(\Delta f)^2\,dx+\frac1{4\pi na^2}\int_D f\,dx+o\left(a^4+\frac1{na^2}\right).\tag{8}
\end{equation}
Minimizing these two positive leading terms yields $a_*\asymp n^{-1/6}$ and $\MISE_D(\widehat f^K_{a_*})\asymp n^{-2/3}$. For $h\asymp n^{-1/10}$ satisfying (A5),
\begin{equation}\label{eq:ratio}
\frac{\MISE_D(\hat{f}_{ns})}{\MISE_D(\widehat f^K_{a_*})}=O(n^{-2/15})\longrightarrow0.\tag{9}
\end{equation}
\end{corollary}

Figure~\ref{fig:sharpen-delta} (left) illustrates the bias-reduction mechanism of data sharpening in one dimension, which extends naturally to two dimensions. The theoretical proofs and computational complexity analysis are provided in Appendices~\ref{app:sec1}--\ref{app:sec8}.

To mitigate edge effects, we can apply an edge correction to NSKIE using an approach similar to that of \citet{Handbook}:
$$
\hat{f}_{ns}^{\mathrm{edge}}(x) = \frac{1}{n} \sum_{i=1}^{n} \frac{K_{H}\{x, \hat{\psi}_{nn}(X_{i})\}}{e(x)}, \qquad e(x) = \int_{W} K_{H}(x, v)\,dv.
$$

Finally, we modify the least-squares cross-validation method (LSCV) of \citet{WJ} to select a data-driven bandwidth matrix $H$. 

\subsection{Grey-scale Delta Metric} \label{delta}

The grey-scale Delta metric of \cite{baddeley}, denoted $\Delta_g$, provides a robust framework for quantifying structural differences between grey-scale images. Within the NESTS framework, $\Delta_g$ is used to measure discrepancies between two estimated intensity maps. This application is particularly suitable because both grey-scale images and intensity maps represent pixel data over a positive, continuous value range, allowing the metric to capture spatial and intensity variations that standard pixel-wise comparisons may overlook.

Let $V\subset\mathbb{R}^2$ denote the pixel raster containing $N_V$ pixels, and let $f:V\rightarrow Z$, where $Z\subset\mathbb{R}^+$ contains $N_Z$ intensity levels, denote the image function assigning each pixel $v\in V$ an intensity $f(v)$. The \emph{subgraph} of $f$ is defined as
$$
\Gamma_f=\{(v,z):v\in V,\ z\in Z,\ z\leq f(v)\}.
$$

\begin{figure}[tbp]
  \centering
  \includegraphics[height=0.27\textwidth,trim=0 40 70 140,clip]{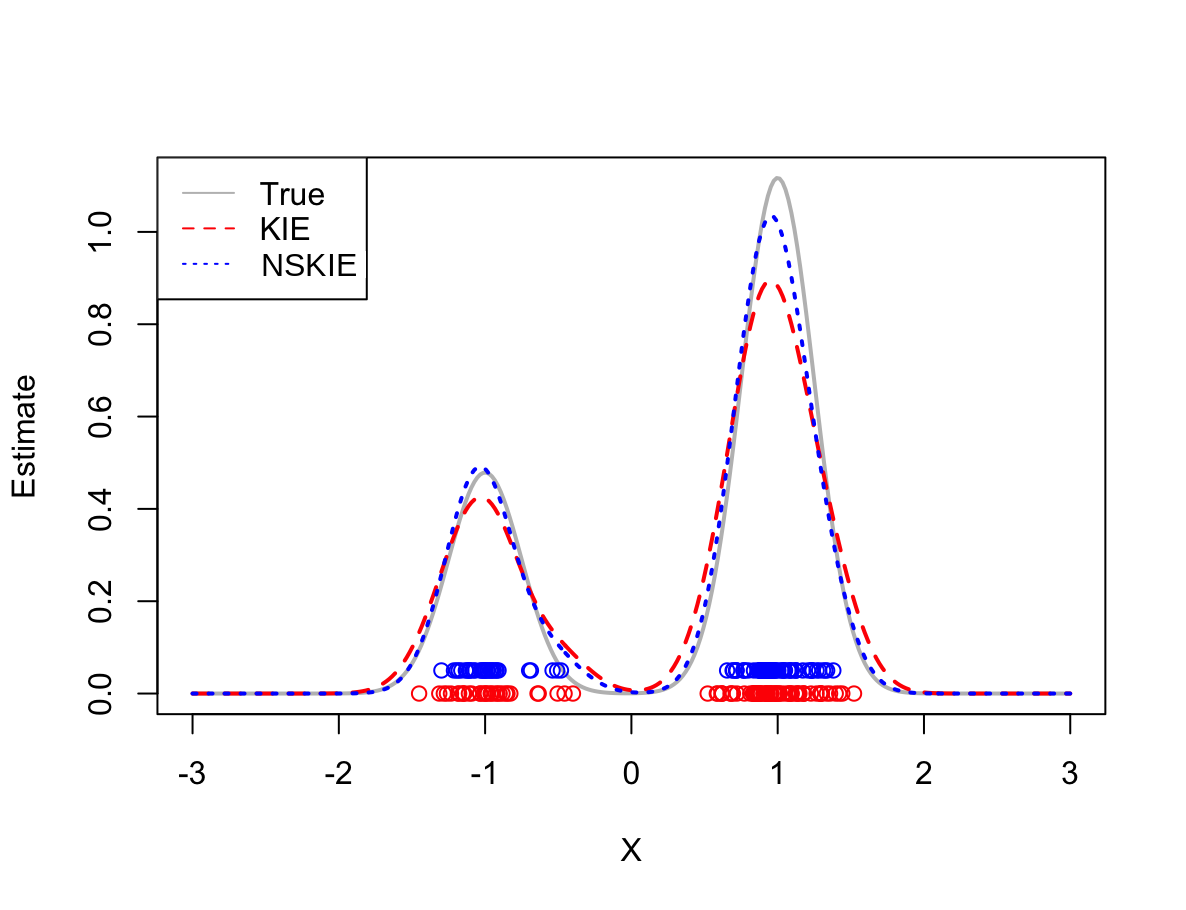}\hspace{0.06\textwidth}%
  \includegraphics[height=0.27\textwidth,trim=10 6 10 20,clip]{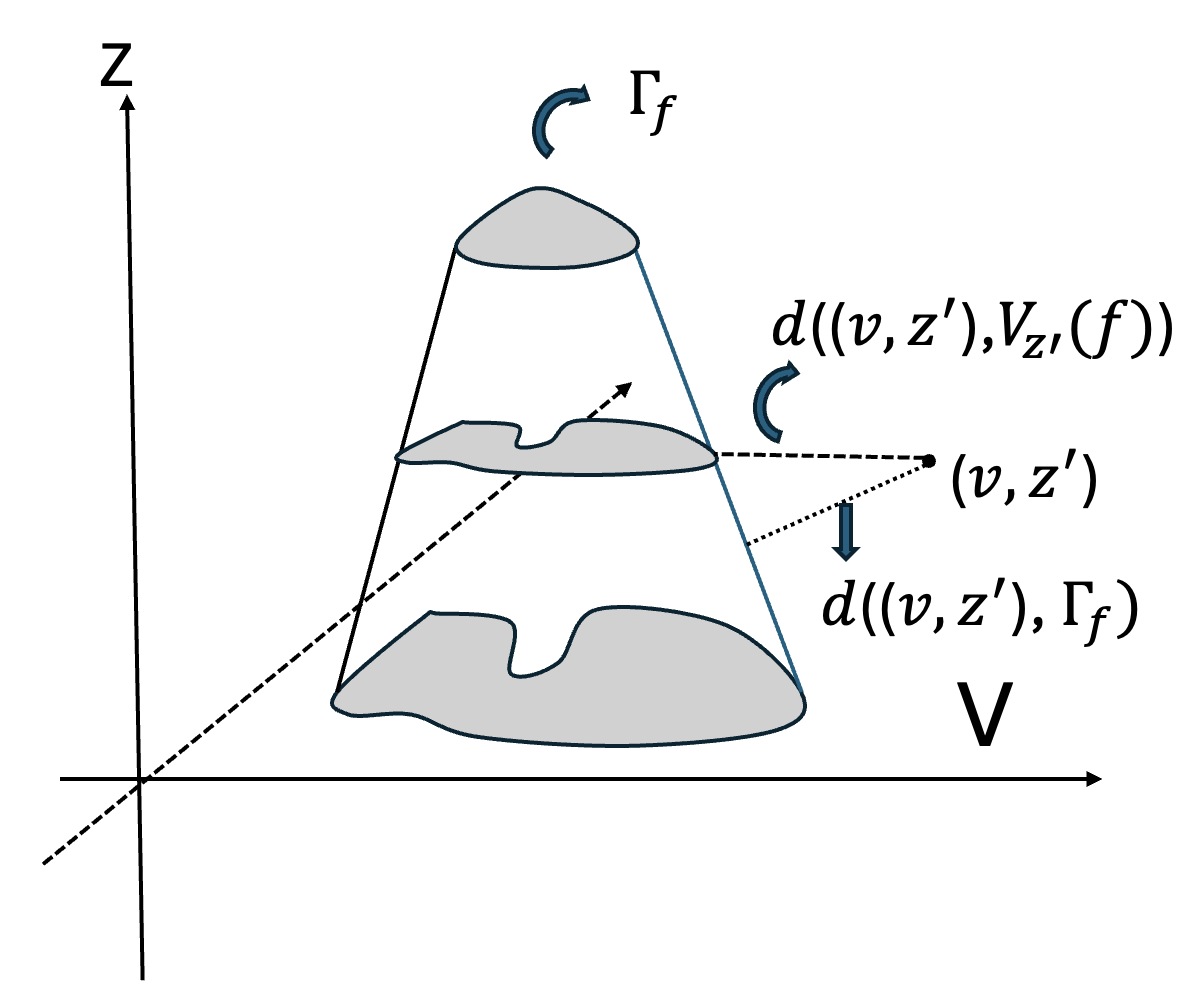}
  \caption{Left: data sharpening (red circles: observed data; blue circles: sharpened data). Right: grey-scale Delta.}
  \label{fig:sharpen-delta}
\end{figure}

The distance from a point $(v,z)\in V\times Z$ to the subgraph $\Gamma_f$ is
$$
d^*\big((v,z),\Gamma_f\big)
=
\min\left(
\inf_{z'\in Z}
\left\{
\max\big[d(v,V_{z'}(f)),|z-z'|\big]
\right\},
c
\right),
$$
where $d$ is the distance transform and $V_{z'}(f)=\{v:f(v)\geq z'\}$ is the binary image obtained by thresholding $f$ at level $z'$. Figure~\ref{fig:sharpen-delta} (right) illustrates this distance.

\begin{definition}[Grey-scale Delta]
\label{def:delta}
Let $A$ and $G$ be two grey-scale images with image functions $f_A(\cdot)$ and $f_G(\cdot)$, respectively. For $1\leq p<\infty$,
$$
\Delta_g(A,G)
=
\left\{
\frac{1}{N_VN_Z}
\sum_{v\in V}\sum_{z\in Z}
\left|
d^*((v,z),\Gamma_A)
-
d^*((v,z),\Gamma_G)
\right|^p
\right\}^{1/p}.
$$
\end{definition}

The parameters $c$ and $p$ jointly control the tradeoff between \emph{misclassification error} and \emph{localization error}: the former concerns incorrectly classified pixels, while the latter measures the spatial displacement of discrepancies. The bounding constant $c$ limits the influence of large distances, whereas the exponent $p$ determines how discrepancies are aggregated. Smaller values of $p$ place relatively greater emphasis on misclassification error, while larger values assign more weight to localization error.

For each intensity level $z\in Z$, define the level-$z$ contribution
$$
\Delta_g(z;A,G)=\Big\{\frac{1}{N_V}\sum_{v\in V}\big|d^*((v,z),\Gamma_A)-d^*((v,z),\Gamma_G)\big|^p\Big\}^{1/p},
$$
so that $\Delta_g(A,G)=\{ N_Z^{-1}\sum_{z\in Z}\Delta_g(z;A,G)^p \}^{1/p}$. The level $z^*$ with the largest contributions identifies where the two surfaces differ most, and we display the sets $\{u:\hat f_1(u)\ge z^*\}$ and $\{u:\hat f_2(u)\ge z^*\}$ on the court to visualize local differences.

In practice, we choose $Z=\{jM/N_Z\}_{j=1}^{N_Z}$, where $M$ is the larger maximum intensity of the two maps and $N_Z$ is sufficiently large. With this choice, the intensity levels are equally spaced between $0$ and $M$, and each level contributes equally to the metric. We henceforth refer to this version as the \emph{linear-scale Delta}, denoted $\Delta_g^{\mathrm{Linear}}$. Although $\Delta_g^{\mathrm{Linear}}$ captures overall discrepancies between two intensity maps, its uniform spacing may overlook differences in low-intensity regions. In particular, differences occurring below the lowest threshold $M/N_Z$ are not captured, while discrepancies affecting only a few low-intensity levels receive relatively little weight.

To address this limitation, we introduce a \emph{log-scale Delta}, denoted $\Delta_g^{\mathrm{Log}}$, to complement $\Delta_g^{\mathrm{Linear}}$ within NESTS. The log-scale Delta follows the same formulation as Definition \ref{def:delta} but uses intensity levels that are equally spaced on the logarithmic scale. Specifically, we define $Z=\{\ell_1,\ldots,\ell_{N_Z}\}$, where
$$
\ell_j
=
\exp\left\{
\log\varepsilon'
+
\frac{j-1}{N_Z-1}
\left(\log M-\log\varepsilon'\right)
\right\},
\qquad j=1,\ldots,N_Z,
$$
with $\varepsilon'=\min\{\varepsilon,M/2\}$ and $\varepsilon>0$ chosen to be sufficiently small.

Compared with linear spacing, logarithmic spacing places more intensity levels in the lower-intensity range, increasing the contribution of discrepancies in these regions. However, this also results in fewer levels near the maximum intensity, potentially reducing sensitivity to differences in high-intensity regions. The linear-scale and log-scale Delta metrics are therefore complementary: $\Delta_g^{\mathrm{Linear}}$ emphasizes discrepancies in higher-intensity regions, while $\Delta_g^{\mathrm{Log}}$ provides greater sensitivity to differences in lower-intensity regions. By incorporating both metrics, NESTS can capture spatial discrepancies across a wider range of intensity levels.

\subsection{Depth-based Kolmogorov--Smirnov (DKSP)}

NESTS also incorporates the depth-based Kolmogorov--Smirnov statistic on polar coordinates (DKSP) of \citet{qi2024made}, which applies a two-dimensional Kolmogorov--Smirnov (KS) statistic to depth-transformed polar coordinates. Unlike the grey-scale Delta metric, which compares estimated intensity surfaces, DKSP is computed directly from the observed point patterns and therefore provides a complementary measure of spatial discrepancy.

Let $s_j=\{s_{j1},\ldots,s_{jn_j}\}$, $j=1,2$, be two observed point patterns with $s_{ji}=(x_{ji},y_{ji})$. Each location is transformed into polar coordinates $(r_{ji},\theta_{ji})$ with the basket as the reference point, so that $r_{ji}$ is the distance from the basket and $\theta_{ji}$ the shooting angle. Using the pooled sample of size $N=n_1+n_2$, the radial and angular coordinates are replaced by their one-dimensional halfspace depths,
\[
D_r(r)=\min\Bigl\{\frac{1}{N}\sum_{i=1}^{N}I(r_i\le r),\ \frac{1}{N}\sum_{i=1}^{N}I(r_i\ge r)\Bigr\},
\]
with $D_\theta$ defined analogously, giving the depth vectors $d_{ji}=\{D_r(r_{ji}),D_\theta(\theta_{ji})\}$. Let $\mathcal{D}_j$ be the depth vectors of pattern $j$, let $Q_k(d)$, $k=1,\ldots,4$, be the four quadrants defined by a depth vector $d$, and let $\widehat{P}_j\{Q_k(d)\}=n_j^{-1}\sum_{i=1}^{n_j}I\{d_{ji}\in Q_k(d)\}$. The DKSP statistic averages the largest quadrant discrepancies evaluated at the points of each sample:
\[
T_{\mathrm{DKSP}}=\frac{\omega_1+\omega_2}{2},\qquad
\omega_j=\max_{d\in\mathcal{D}_j}\max_{k=1,\ldots,4}\bigl|\widehat{P}_1\{Q_k(d)\}-\widehat{P}_2\{Q_k(d)\}\bigr|.
\]
Larger values of $T_{\mathrm{DKSP}}$ indicate greater differences between the two patterns in shooting distance and direction, which intensity-based comparisons may not fully capture. Within NESTS, $T_{\mathrm{DKSP}}$ is combined with the two grey-scale Delta statistics, computed on linearly and logarithmically spaced intensity levels, by the nonparametric combination permutation test of Section~\ref{hypo}.

\subsection{Nonparametric Combination Permutation Test on Spatial Point Patterns}\label{hypo}

To test whether two observed spatial point patterns differ, NESTS combines several measures of spatial discrepancy through a nonparametric combination (NPC) permutation test. Let $s_1=\{s_{11},\ldots,s_{1n_1}\}$ and $s_2=\{s_{21},\ldots,s_{2n_2}\}$, with $s_{ji}\in\mathbb{R}^2$, be two point patterns in the observation window $W$ with normalized intensity functions $f_1$ and $f_2$. We test $H_0:f_1(u)=f_2(u)$ for all $u\in W$ against the alternative that they differ for some $u\in W$. Conditioning on the sample sizes $n_1$ and $n_2$ focuses the test on the spatial distributions of the patterns rather than their numbers of points, so patterns of unequal size can be compared.

NESTS uses three complementary statistics, each larger when the patterns differ more: the linear- and log-scale grey-scale Deltas, $\Delta_g^{\mathrm{Linear}}$ and $\Delta_g^{\mathrm{Log}}$, which compare NSKIE intensity surfaces and emphasize different intensity ranges, and the depth-based Kolmogorov--Smirnov statistic $T_{\mathrm{DKSP}}$, which compares the depth-transformed coordinates of the points directly.

Significance is assessed by permutation: under $H_0$, with independent observations from a common spatial density, the sample labels are exchangeable given the pooled points and the sample sizes. We pool the patterns into $z=s_1\cup s_2$ of $N=n_1+n_2$ points and permute $z$ at random $B$ times, each time splitting it into patterns of sizes $n_1$ and $n_2$. So that observed and permuted patterns are treated alike, the NSKIE bandwidth is selected from the pooled data, adjusted for each sample size and held fixed across permutations.

For the observed patterns ($b=0$) and each permuted pair ($b=1,\ldots,B$), we compute $T_{\mathrm{Linear}}^{(b)}=\Delta_g^{\mathrm{Linear}}(\widehat f_1^{(b)},\widehat f_2^{(b)})$, $T_{\mathrm{Log}}^{(b)}=\Delta_g^{\mathrm{Log}}(\widehat f_1^{(b)},\widehat f_2^{(b)})$ and $T_{\mathrm{DKSP}}^{(b)}=T_{\mathrm{DKSP}}(s_1^{(b)},s_2^{(b)})$, and the permutation $p$-value of each statistic $v\in\{\mathrm{Linear},\mathrm{Log},\mathrm{DKSP}\}$ for labeling $b$,
$$
p_v^{(b)}=\frac{1}{B+1}\sum_{r=0}^{B}I\left\{T_v^{(r)}\geq T_v^{(b)}\right\}.
$$
The three $p$-values are combined by Tippett's minimum-$p$ method \citep{tippett1931}, $T_{\mathrm{NPC}}^{(b)}=\min\{p_{\mathrm{Linear}}^{(b)},p_{\mathrm{Log}}^{(b)},p_{\mathrm{DKSP}}^{(b)}\}$, which suits statistics sensitive to different types of discrepancy, since a strong departure in any one of them can lead to rejection. Because the statistics may be dependent, the minimum $p$-value is not itself the final $p$-value; its significance is evaluated against the joint permutation distribution, which preserves their dependence \citep{pesarin2010permutation}:
$$
p_{\mathrm{NESTS}}=\frac{1}{B+1}\sum_{b=0}^{B}I\left\{T_{\mathrm{NPC}}^{(b)}\leq T_{\mathrm{NPC}}^{(0)}\right\}.
$$
We reject $H_0$ when $p_{\mathrm{NESTS}}\leq\alpha$. Under exchangeability, this controls the Type~I error while accounting for the dependence among the three statistics. Algorithm~\ref{alg:nest} summarizes the procedure.

\begin{algorithm}[tbp]
\caption{NESTS: Nonparametric Evidence-combining Spatial Test with Sharpened intensities}
\label{alg:nest}
\small
\textbf{Input}: Two point patterns $s_1,s_2$ with sample sizes $n_1,n_2$; number of nearest neighbors $k_1$ and $k_2$ for each point patterns; number of permutations $B$; significance level $\alpha$.

\textbf{Result}: Combined permutation $p$-value $p_{\mathrm{NESTS}}$ and hypothesis-testing decision.

\begin{algorithmic}[1]
\State Pool the two patterns: $z=s_1\cup s_2$, $N=n_1+n_2$.
\State Estimate the NSKIE bandwidth $h$ from $z$. Set $h_j=h\left(N/(n_j)\right)^{1/10}$, $j=1,2$.
\For{$b=1,\ldots,B$}
    \State Randomly permute $z$ and split it into $s_1^{(b)}$ and $s_2^{(b)}$ of sizes $n_1$ and $n_2$.
\EndFor
\For{$b=0,\ldots,B$}
    \State Compute $\widehat f_j^{(b)}=\mathrm{NSKIE}(s_j^{(b)};h_j;k_j)$, $j=1,2$; $T_{\mathrm{Linear}}^{(b)}$, $T_{\mathrm{Log}}^{(b)}$, $T_{\mathrm{DKSP}}^{(b)}$.
\EndFor
\For{$b=0,\ldots,B$}
    \For{$v\in\{\mathrm{Linear},\mathrm{Log},\mathrm{DKSP}\}$}
        \State $p_v^{(b)}=\dfrac{1}{B+1}\displaystyle\sum_{r=0}^{B}I\{T_v^{(r)}\geq T_v^{(b)}\}$.
    \EndFor
    \State $T_{\mathrm{NPC}}^{(b)}=\min\{p_{\mathrm{Linear}}^{(b)},p_{\mathrm{Log}}^{(b)},p_{\mathrm{DKSP}}^{(b)}\}$.
\EndFor
\State $p_{\mathrm{NESTS}}=\dfrac{1}{B+1}\displaystyle\sum_{b=0}^{B}I\{T_{\mathrm{NPC}}^{(b)}\leq T_{\mathrm{NPC}}^{(0)}\}$. Reject $H_0$ if $p_{\mathrm{NESTS}}\leq\alpha$.
\end{algorithmic}
\end{algorithm}

\section{Simulation} \label{sim}

This section addresses two primary objectives. First, we evaluate whether NSKIE outperforms competing intensity estimators; an ideal candidate for identifying local variations and for implementation within the testing framework should simultaneously exhibit low bias and computational efficiency. Second, we assess the performance of the NESTS framework, where an effective test is characterized by high statistical power—demonstrating sensitivity to subtle variations between spatial point processes—while remaining robust to stochastic noise so as to maintain a controlled Type I error rate.

\begin{figure}[tbp]
    \centering
    \includegraphics[width=0.7\linewidth]{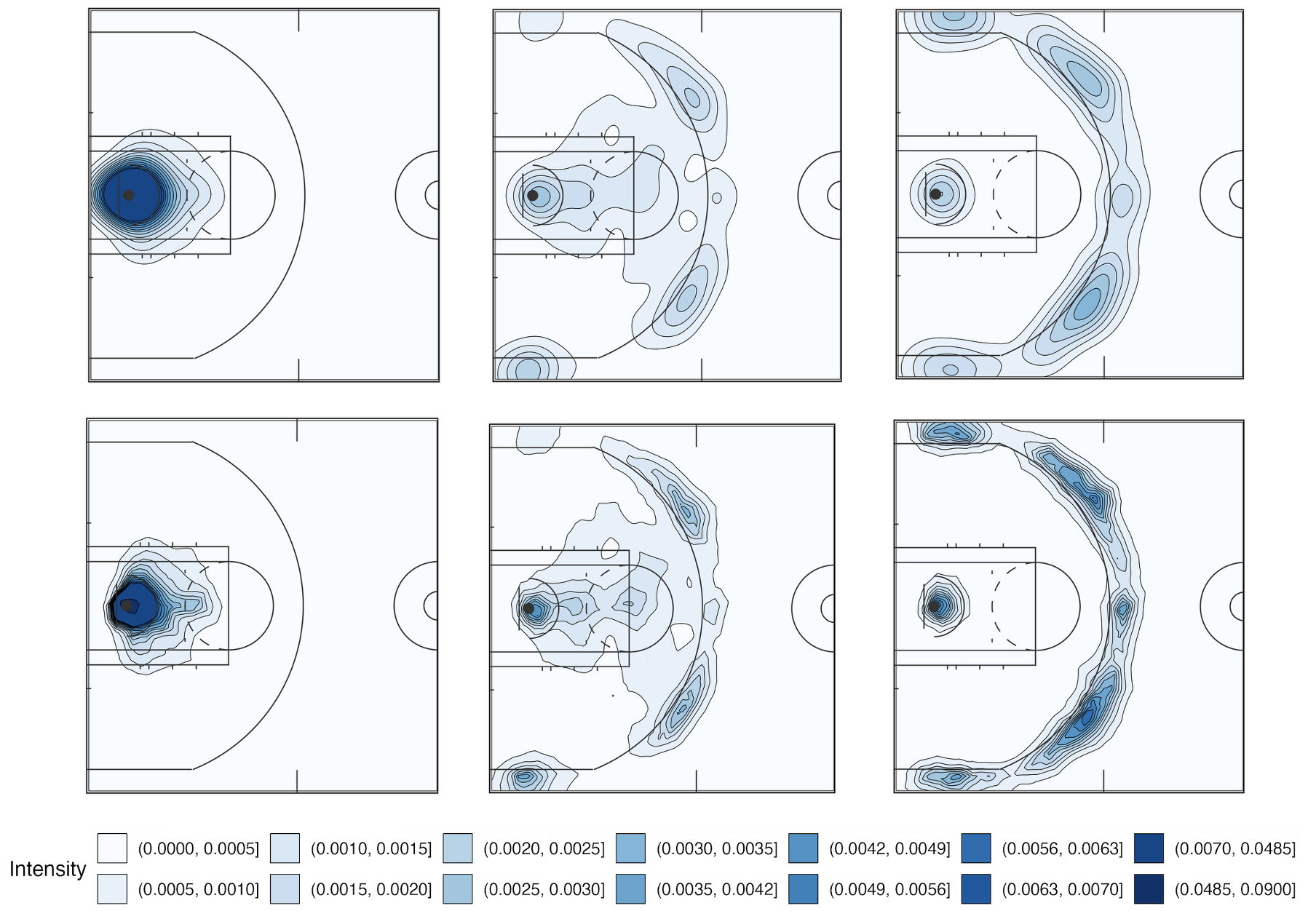} %
    \caption{Intensity maps for Andre Drummond (AD), Bryn Forbes (BF), and Wayne Ellington (WE) with KIE (top) and LGCP (bottom) estimation methods.}
    \label{fig:combined_intensity_maps}
\end{figure}

The spatial point processes employed in this section are derived from the NBA dataset detailed in Section \ref{data}. To estimate the point processes from the observed point patterns of Andre Drummond (AD), Bryn Forbes (BF), and Wayne Ellington (WE), we employed both Kernel Intensity Estimation (KIE) and Log-Gaussian Cox Processes via Integrated Nested Laplace Approximation (LGCP). The resulting intensity maps, illustrated in Figure \ref{fig:combined_intensity_maps}, serve as the true intensity surfaces for all subsequent point pattern simulations. Each simulated point pattern is generated independently from the corresponding intensity.

\subsection{Intensity Estimation}\label{sec:sim-est}

We generated $1000$ realizations (each with 600 observations) from each of the six intensity maps in Figure~\ref{fig:combined_intensity_maps} and estimated each by six estimators: (1) classic KIE; (2) sharpened KIE (SKIE) \citep{choi1999miscellanea}; (3) the proposed NSKIE, with $k$ chosen as in Section~\ref{sec:sensitivity}; (4) variable KIE (VKIE) \citep{abramson1982bandwidth}; (5) the log-Gaussian Cox process fitted by the integrated nested Laplace approximation (LGCP) \citep{hu2021bayesian}; and (6) diffusion smoothing \citep{baddeley2022diffusion}. Accuracy is measured by the integrated squared error (ISE) $\int\{\hat f(x)-f(x)\}^2\,dx$, the integrated absolute error (IAE) $\int|\hat f(x)-f(x)|\,dx$ and the Kullback--Leibler divergence (KL) $\int f(x)\log\{f(x)/\hat f(x)\}\,dx$.

\begin{figure}[tbp]
    \centering
    \includegraphics[width=0.8\linewidth]{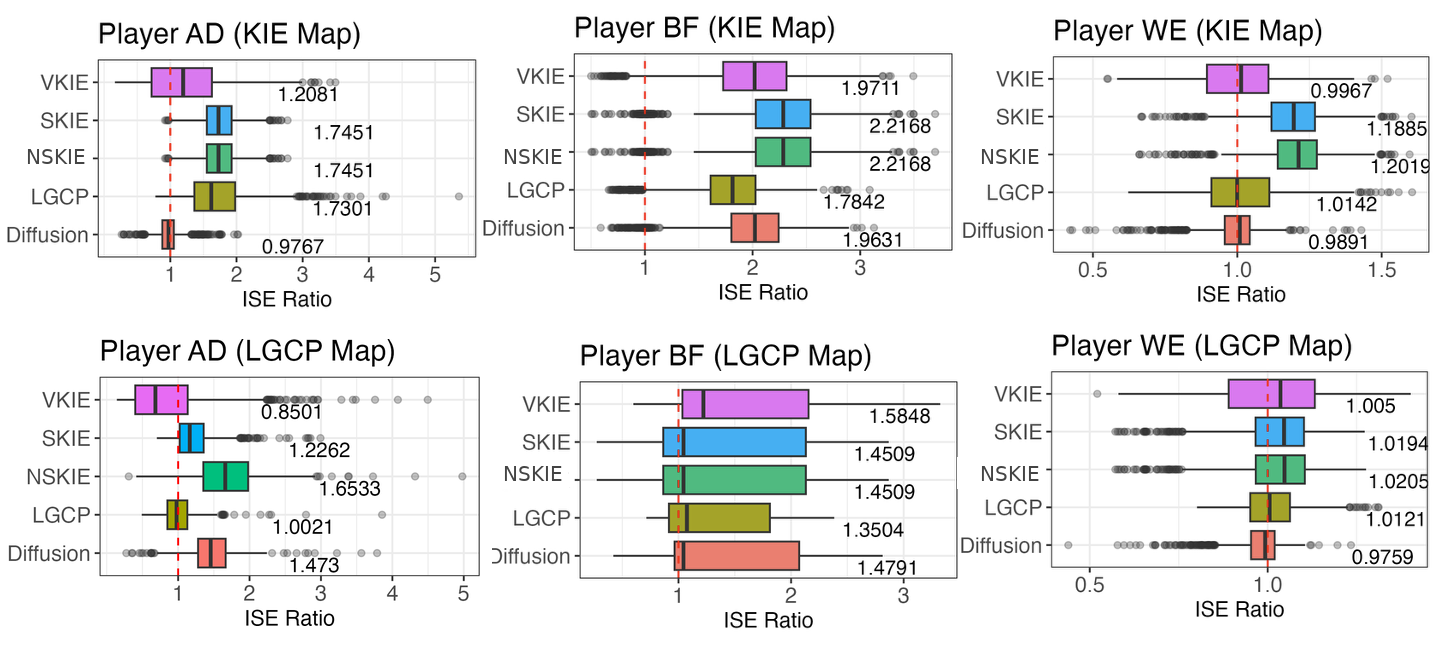}
    \caption{Comparison of Intensity Estimators: ISE ratio. (Numbers adjacent to the boxplots are the means.)}
    \label{fig:sim_int}
\end{figure}

To compare estimator performance, we utilize an evaluation ratio defined as the measure of the KIE model divided by that of the alternative model. As illustrated in Figure \ref{fig:sim_int}, NSKIE demonstrates superior performance in terms of ISE. The IAE and KL ratios are shown in Figure~\ref{app:fig:sim_int_extra} in Appendix~\ref{app:sec9}. In contrast, no single model emerges as superior across all cases for the IAE. Regarding KL, LGCP and VKIE significantly outperform other models in player AD intensity maps. Overall, NSKIE surpasses both KIE and SKIE in nearly every scenario. Based on the simulation studies, we choose NSKIE as our estimator in NESTS.

\subsection{Testing}

To examine the type I error rate and the power of the test, we consider different scenarios to evaluate different testing frameworks. We compare NESTS to three testing methods in \cite{qi2024made}: 

\begin{enumerate}
    \item Two-dimensional Kolmogorov-Smirnov (KS) test
    \item Two-dimensional KS test on polar coordinate system
    \item Depth-based two-dimensional KS test on polar coordinate system
\end{enumerate}
Let $S_{AD}, S_{BF}, S_{WE}$ be the point processes of player AD, BF and WE in Figure \ref{fig:combined_intensity_maps}. Also, for all the tests, we set the significance level to be $5 \%$, and each simulated point pattern consists of 500 observations.

 \subsubsection{Type I Error}

To evaluate the Type I error rate, we tested the null hypotheses $H_{0}:S_{AD}=S_{AD'}$, $H_{0}:S_{BF}=S_{BF'}$, and $H_{0}:S_{WE}=S_{WE'}$ using realizations generated from the same underlying distributions. For each intensity map, we generated $600$ random realizations and paired them without replacement to perform $300$ independent tests per player. As shown in Table \ref{tab:t2}, no test consistently outperforms the others across all scenarios, but all yield empirical Type I error rates relatively close to the nominal significance level.

\begin{table}[tbp]
\centering
\footnotesize
\setlength{\tabcolsep}{3pt}
\caption{Type I error rate.}
\label{tab:t2}
\begin{adjustbox}{max width=\linewidth}
\begin{tabular}{lcccccc}
\toprule
\multirow{2}{*}{\textbf{Methods}} & \multicolumn{2}{c}{\textbf{AD}} & \multicolumn{2}{c}{\textbf{BF}} & \multicolumn{2}{c}{\textbf{WE}} \\
\cmidrule(lr){2-3} \cmidrule(lr){4-5} \cmidrule(lr){6-7}
 & KIE & LGCP & KIE & LGCP & KIE & LGCP \\
\midrule
NESTS & 0.060 & 0.043 & 0.023 & 0.060 & 0.033 & 0.033 \\
KS      & 0.060 & 0.063 & 0.080 & 0.050 & 0.067 & 0.053 \\
KSP     & 0.057 & 0.063 & 0.073 & 0.050 & 0.063 & 0.090 \\
DKSP    & 0.047 & 0.040 & 0.053 & 0.073 & 0.080 & 0.067 \\
\bottomrule
\end{tabular}
\end{adjustbox}
\end{table}

\subsubsection{Power of Test - Two Different Players}

To evaluate the methods' ability to distinguish substantially different spatial patterns, we tested the null hypotheses $H_{0}:S_{AD}=S_{BF}$ and $H_{0}:S_{BF}=S_{WE}$. For each hypothesis, we generated $100$ random realizations from each intensity map. All testing methods rejected the null hypotheses in every test.

\begin{figure}[tbp]
    \centering
    \subfloat[Variation\label{fig:t3}]{%
        \includegraphics[width=0.36\linewidth]{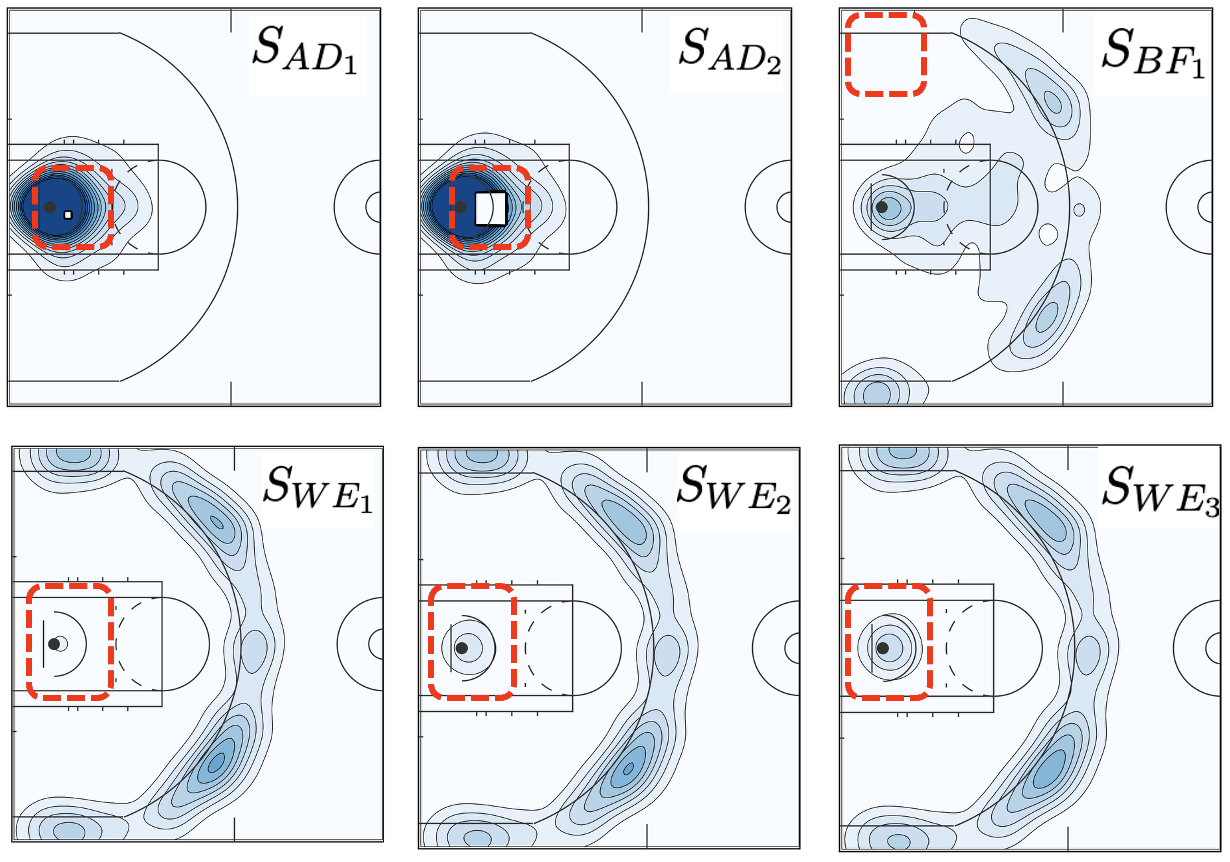}}\hspace{0.06\linewidth}%
    \subfloat[Translation\label{fig:t4}]{%
        \includegraphics[width=0.5\linewidth]{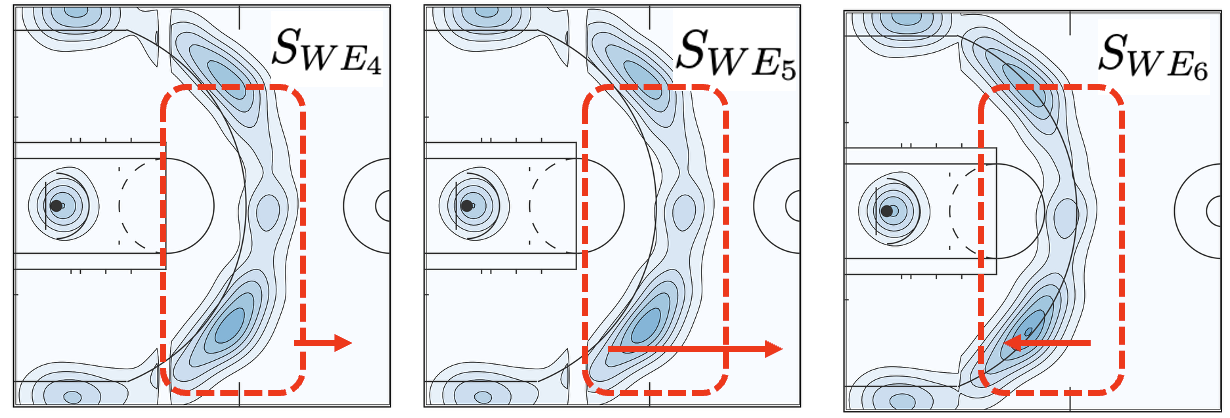}}
    \caption{Modification of Intensity Maps in Section \ref{t3t4}.}
    \label{fig:t3t4}
\end{figure}

\subsubsection{Power of Test - Variation and Translation on the Intensity Map} \label{t3t4}

To evaluate the power of the tests regarding subtle variations in point processes, we modified the intensity maps of $S_{AD}$, $S_{BF}$, and $S_{WE}$ in Figure \ref{fig:combined_intensity_maps}. The modified intensity maps are shown in Figure \ref{fig:t3t4} and the modified regions are circled in red. Figure \ref{fig:t3} decreases the intensity near the restricted area of $S_{AD}$, lowers the intensity near the corner of $S_{BF}$, and reduces $S_{WE}$'s central regions by $80\%$, $50\%$, and $25\%$. Figure \ref{fig:t4} moves the intensities of $S_{WE}$ at the three-point areas to test the impact of translation. For each scenario, we independently generate 100 pairs of point patterns from the original and modified intensity maps, respectively, and calculate the empirical rejection rate over these 100 tests.

Table~\ref{tab:t3t4} reports the empirical rejection rates under both KIE- and LGCP-generated point patterns. No method consistently dominates across all scenarios. NESTS achieves comparable power for $S_{AD}$ and $S_{BF}$ but generally outperforms the competing methods in detecting localized intensity reductions in $S_{WE}$. For spatial translations, its performance remains competitive, although KSP and DKSP achieve higher power in some cases. Overall, NESTS demonstrates strong sensitivity to localized intensity changes while maintaining competitive performance across different spatial alternatives.

\begin{table}[tbp]
\centering
\footnotesize
\setlength{\tabcolsep}{3pt}
\caption{Rejection rates: variation and translation of the intensity map.}
\label{tab:t3t4}
\begin{adjustbox}{max width=\linewidth}
\begin{tabular}{lcccccc}
\toprule
\multirow{2}{*}{\textbf{Methods}} & \multicolumn{2}{c}{$H_{0}\colon S_{AD}=S_{AD_{1}}$} & \multicolumn{2}{c}{$H_{0}\colon S_{AD}=S_{AD_{2}}$} & \multicolumn{2}{c}{$H_{0}\colon S_{BF}=S_{BF_{1}}$} \\
\cmidrule(lr){2-3} \cmidrule(lr){4-5} \cmidrule(lr){6-7}
 & KIE & LGCP & KIE & LGCP & KIE & LGCP \\
\midrule
NESTS & 0.06 & 0.05 & 0.92 & 0.84 & 0.09 & 0.05 \\
KS      & 0.03 & 0.05 & 0.99 & \best{1.00} & 0.05 & 0.04 \\
KSP     & 0.07 & 0.05 & 0.99 & 0.97 & \best{0.09} & \best{0.07} \\
DKSP    & \best{0.08} & \best{0.09} & \best{1.00} & 0.86 & 0.08 & 0.05 \\
\midrule
\multirow{2}{*}{\textbf{Methods}} & \multicolumn{2}{c}{$H_{0}\colon S_{WE}=S_{WE_{1}}$} & \multicolumn{2}{c}{$H_{0}\colon S_{WE}=S_{WE_{2}}$} & \multicolumn{2}{c}{$H_{0}\colon S_{WE}=S_{WE_{3}}$} \\
\cmidrule(lr){2-3} \cmidrule(lr){4-5} \cmidrule(lr){6-7}
 & KIE & LGCP & KIE & LGCP & KIE & LGCP \\
\midrule
NESTS & \best{0.94} & \best{0.73} & \best{0.47} & \best{0.26} & 0.11 & \best{0.10} \\
KS      & 0.49 & 0.42 & 0.23 & 0.13 & \best{0.13} & 0.04 \\
KSP     & 0.53 & 0.42 & 0.28 & 0.14 & \best{0.13} & 0.05 \\
DKSP    & 0.38 & 0.36 & 0.19 & 0.11 & 0.07 & 0.09 \\

\midrule
\multirow{2}{*}{\textbf{Methods}} & \multicolumn{2}{c}{$H_{0}\colon S_{WE}=S_{WE_{4}}$} & \multicolumn{2}{c}{$H_{0}\colon S_{WE}=S_{WE_{5}}$} & \multicolumn{2}{c}{$H_{0}\colon S_{WE}=S_{WE_{6}}$} \\
\cmidrule(lr){2-3} \cmidrule(lr){4-5} \cmidrule(lr){6-7}
 & KIE & LGCP & KIE & LGCP & KIE & LGCP \\
\midrule
NESTS & 0.73 & 0.98 & \best{1.00} & \best{1.00} & 1.00 & 1.00 \\
KS      & 0.49 & 0.53 & 0.94 & 0.96 & 1.00 & 1.00 \\
KSP     & \best{0.89} & 0.98 & \best{1.00} & \best{1.00} & 1.00 & 1.00 \\
DKSP    & 0.85 & \best{1.00} & \best{1.00} & \best{1.00} & 1.00 & 1.00 \\

\bottomrule
\end{tabular}
\end{adjustbox}
\end{table}

\subsubsection{Power of the Test - Perturbation on the Intensity Map}

To assess the sensitivity of the tests to subtle spatial differences, we introduced random perturbations to the original intensity maps of $S_{AD}$, $S_{BF}$, and $S_{WE}$. The null hypothesis is that the original and perturbed point processes share the same underlying spatial distribution. Two types of nonnegative noise $\epsilon$ were considered:

\begin{itemize}
    \item Half-Gaussian distribution (H-Gau):
    $\epsilon \sim |N(0,\sigma^{2})|$
    \item Lognormal distribution (LogN):
    $\log(\epsilon) \sim N(-3.5,\sigma^{2})$
\end{itemize}

We varied $\sigma^2$ to investigate the performance of each method under different levels of perturbation. Table~\ref{tab:t5} reports the empirical rejection rates for the LGCP-generated point patterns, and Table~\ref{app:tab:t5-kie} in Appendix~\ref{app:sec10} reports them for the KIE-generated point patterns. NESTS consistently achieves the highest rejection rates across all scenarios, with particularly substantial improvements for $S_{BF}$ and $S_{WE}$ under small perturbations. Although the power of the competing methods generally increases with the noise variance, NESTS maintains superior or comparable performance throughout, demonstrating its strong sensitivity to subtle changes in spatial intensity patterns.

Overall, the simulation results demonstrate that NESTS maintains empirical Type I error rates close to the nominal significance level while exhibiting strong power across a range of spatial alternatives. Its performance is competitive in detecting localized intensity changes and spatial translations, and it consistently outperforms the competing methods under random perturbations. These findings highlight NESTS's effectiveness in detecting subtle differences between spatial point processes.

\begin{table}[tbp]
\centering
\footnotesize
\setlength{\tabcolsep}{4pt}
\renewcommand{\arraystretch}{1.02}
\caption{Rejection rates under perturbations of the LGCP maps. Each cell reports AD\,$|$\,BF\,$|$\,WE. The results for the KIE maps are in Table~\ref{app:tab:t5-kie}.}
\label{tab:t5}
\begin{adjustbox}{max width=\linewidth}
\begin{tabular}{@{}llcccc@{}}
\toprule
\textbf{Map} & \textbf{$\sigma^2$}
& \textbf{KS} & \textbf{KSP} & \textbf{DKSP} & \textbf{NESTS} \\
\midrule
\multirow{5}{*}{\shortstack[l]{LGCP\\H-Gau}}
& 0.001 & \trio{.58}{.16}{.10} & \trio{.71}{.30}{.12} & \trio{.66}{.22}{.25} & \trio{\best{.97}}{\best{.65}}{\best{.61}} \\
& 0.01 & \trio{\best{1}}{.79}{.38} & \trio{\best{1}}{.96}{.76} & \trio{\best{1}}{.80}{.97} & \trio{\best{1}}{\best{1}}{\best{1}} \\
& 0.025 & \trio{\best{1}}{.99}{.71} & \trio{\best{1}}{\best{1}}{.98} & \trio{\best{1}}{.97}{\best{1}} & \trio{\best{1}}{\best{1}}{\best{1}} \\
& 0.05 & \trio{\best{1}}{\best{1}}{.94} & \trio{\best{1}}{\best{1}}{\best{1}} & \trio{\best{1}}{\best{1}}{\best{1}} & \trio{\best{1}}{\best{1}}{\best{1}} \\
& 0.075 & \trio{\best{1}}{\best{1}}{.99} & \trio{\best{1}}{\best{1}}{\best{1}} & \trio{\best{1}}{\best{1}}{\best{1}} & \trio{\best{1}}{\best{1}}{\best{1}} \\
\cmidrule(lr){1-6}
\multirow{5}{*}{\shortstack[l]{LGCP\\LogN}}
& 0.05 & \trio{.84}{.23}{.11} & \trio{.93}{.26}{.15} & \trio{.89}{.26}{.36} & \trio{\best{.99}}{\best{.76}}{\best{.68}} \\
& 0.5 & \trio{.98}{.31}{.16} & \trio{.98}{.40}{.22} & \trio{.98}{.37}{.51} & \trio{\best{1}}{\best{.90}}{\best{.88}} \\
& 1 & \trio{\best{1}}{.38}{.20} & \trio{\best{1}}{.57}{.32} & \trio{\best{1}}{.50}{.74} & \trio{\best{1}}{\best{.99}}{\best{.95}} \\
& 1.25 & \trio{\best{1}}{.48}{.17} & \trio{\best{1}}{.68}{.48} & \trio{\best{1}}{.49}{.80} & \trio{\best{1}}{\best{.99}}{\best{.97}} \\
& 2 & \trio{\best{1}}{.73}{.33} & \trio{\best{1}}{.90}{.75} & \trio{\best{1}}{.79}{.99} & \trio{\best{1}}{\best{1}}{\best{1}} \\
\bottomrule
\end{tabular}
\end{adjustbox}
\end{table}

\subsection{Sensitivity Analysis}\label{sec:sensitivity}

NESTS depends on the number of nearest neighbors $k$ in NSKIE, the bandwidth $h$ and the number of permutations $B$. In the preceding analyses, $h$ is the LSCV bandwidth of Section~\ref{NSKIE}, $k=0.1n$ for the two WE maps and the AD LGCP map and $k=0.5n$ for the other three maps and the NBA application, and $B=499$. Appendix~\ref{app:sec11} varies each choice. NSKIE improves on KIE in mean ISE for every map and every $k$ from $0.1n$ to $n$; $k$ matters mainly for strongly concentrated patterns such as AD, where the best $k$ differs between the KIE and LGCP maps, which supports our defaults. Across $k\in\{0.1n,0.5n,0.95n\}$ and bandwidths from $0.75\hat h$ to $1.25\hat h$, the empirical Type I error rates of NESTS stay close to $0.05$ and power is insensitive to $k$; a larger bandwidth adds power mainly for broad, moderate intensity changes. For $B\ge299$, the rejection rates differ by at most $0.04$, whereas $B=99$ is conservative and loses power, so $B=499$ gives results indistinguishable from $B=699$.

\section{Applications to NBA Shot Patterns}\label{nba}

We return to the four questions of Section~\ref{data}. Sections~\ref{sec:q1}--\ref{sec:q3} answer Q1--Q3 with NESTS at the $0.05$ level with $499$ permutations, and each answers Q4 by mapping where the two shot patterns differ most, using NSKIE and the grey-scale Delta metric as in Figure~\ref{fig:workflow_b}. Because NESTS conditions on the observed numbers of shots, it compares where shots occur rather than how many, so players with very different shot volumes can be compared directly.

\subsection{Location-dependent success}\label{sec:q1}

For each player, let $S_{\mathrm{Made}}$ and $S_{\mathrm{Miss}}$ denote the point processes of made and missed shots; we test $H_0: S_{\mathrm{Made}} = S_{\mathrm{Miss}}$. Of the 191 players, $82.2\%$ have $p$-values below $0.01$, $11.0\%$ between $0.01$ and $0.05$, and $6.8\%$ above $0.05$, so $H_0$ is rejected for $93.2\%$. For most players, makes and misses are therefore not random outcomes superimposed on a single shot map, and the overall field goal percentage averages over regions of markedly different efficiency. Conclusions about individual players should account for multiplicity (Section~\ref{discussion}).

\begin{figure}[tbp]
    \centering
    \includegraphics[width=\linewidth]{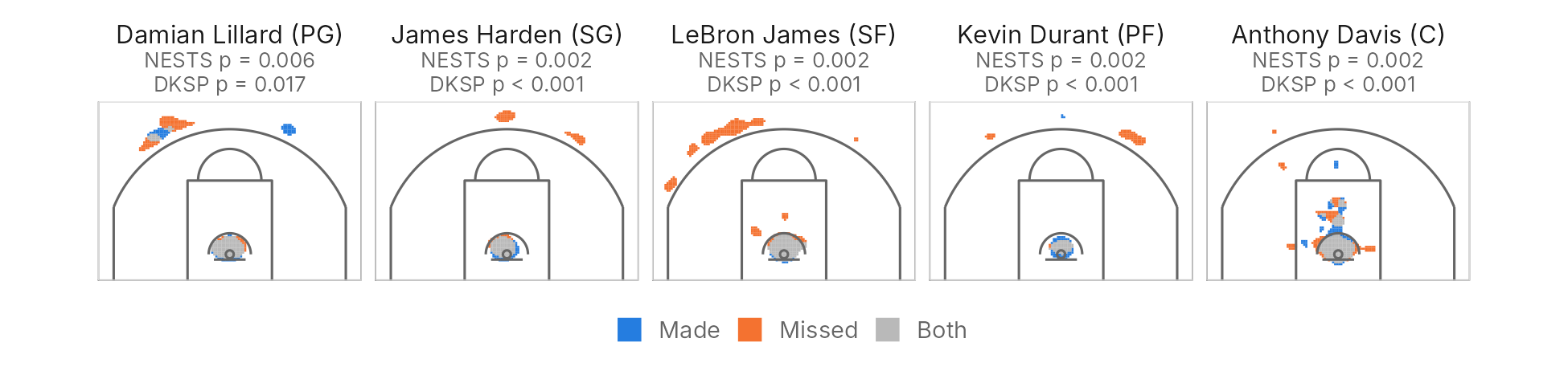}
    \caption{Made versus missed shots of the 2017--2018 All-NBA First Team players; panel titles give the NESTS and DKSP $p$-values. Each court shows the regions where only the made-shot NSKIE surface (blue), only the missed-shot surface (orange), or both surfaces (grey) exceed the intensity level at which the grey-scale Delta between the two level sets is largest.}
    \label{fig:nba-awards-maps}
\end{figure}

Elite scorers are no exception: $H_0$ is rejected for all five 2017--2018 All-NBA First Team players, with NESTS $p$-values from $0.002$ to $0.006$ (panel titles of Figure~\ref{fig:nba-awards-maps}). Location-specific training and shot-selection guidance therefore remain relevant to them, and defenses can aim to keep them away from the regions where their made shots concentrate.

Figure~\ref{fig:nba-awards-maps} shows where their made and missed shots differ. For every player, the restricted area is a high-intensity region for both (grey): even elite finishers miss many shots at the rim. Missed-only regions lie mostly beyond the arc, above the break for Harden and Durant and on one wing for James; James and Davis also have missed-only regions in the paint just outside the restricted area. Only Lillard has a made-only region beyond the arc, on one wing, consistent with his reputation as a long-range shooter. For a defense, the missed-only regions may suggest where to steer each player.

\begin{figure}[tbp]
    \centering
    \includegraphics[width=0.74\linewidth]{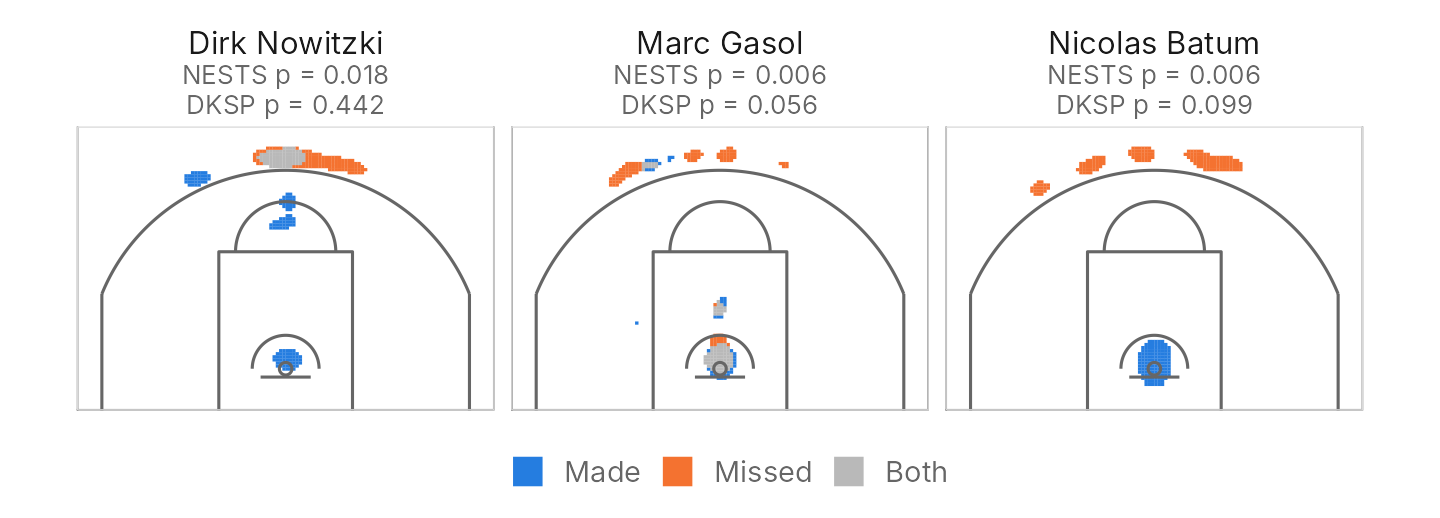}
    \caption{Made versus missed shots of three players rejected by NESTS but not by DKSP, 2017--2018, shown as in Figure~\ref{fig:nba-awards-maps}.}
    \label{fig:nest-dksp-ex}
\end{figure}

We also applied the DKSP test of \citet{qi2024made} to the same 191 players. At the $0.05$ level, DKSP rejects $H_0$ for $85.3\%$ of players, and the two tests disagree for 17 players, 16 of whom are rejected by NESTS only; Figure~\ref{fig:nest-dksp-ex} shows three of them. Nicolas Batum made $70\%$ of his attempts at the rim; his made shots dominate the restricted area and his misses the three-point arc (NESTS $p=0.006$, DKSP $p=0.099$). Marc Gasol, a center who took $31\%$ of his attempts from three, shows the same contrast, with DKSP just short of significance (NESTS $p=0.006$, DKSP $p=0.056$). Dirk Nowitzki took only $5\%$ of his attempts at the rim and most of the rest from the mid-range and beyond the arc; his made shots are relatively denser at the rim and near the free-throw line, the spot of his one-legged fadeaway, and his misses beyond the arc at the top of the key (NESTS $p=0.018$, DKSP $p=0.442$). In all three cases the contrast is between shots near the basket and from long range, which NESTS detects and DKSP misses.

\subsection{Player comparison}\label{sec:q2}

To address Q2, we test whether the made shots of two players arise from the same point process, for players at the same and at different positions in 2017--2018 (Table~\ref{tab:nba-pairs}). The point guards Damian Lillard and Ben Simmons differ ($p=0.002$): a shared position does not imply scoring from the same regions, since one player may create offense from the perimeter and another through drives and paint touches. The shooting guards Victor Oladipo and Lance Stephenson, who differ in awards and reputation, show no evidence of a difference ($p=0.774$); a non-rejection does not establish equality, but the data give no evidence that they score from different regions. The small forwards LeBron James and Paul George differ ($p=0.002$): $62\%$ of James's made field goals came at the rim, whereas $42\%$ of George's came from three.

\begin{table}[htbp]
    \centering\small
    \caption{NESTS $p$-values for pairwise comparisons of made-shot patterns, 2017--2018. Awards: $^{a}$All-NBA First Team, $^{b}$All-NBA Third Team, $^{c}$Most Improved Player, $^{d}$Rookie of the Year.}
    \label{tab:nba-pairs}
    \begin{adjustbox}{max width=\linewidth}
\begin{tabular}{llc}
        \toprule
        \textbf{Player 1} & \textbf{Player 2} & \textbf{$p$-value} \\
        \midrule
        \multicolumn{3}{l}{\emph{Same position}} \\
        Damian Lillard (PG)$^{a}$ & Ben Simmons (PG)$^{d}$  & 0.002 \\
        Victor Oladipo (SG)$^{c}$ & Lance Stephenson (SG)   & 0.774 \\
        LeBron James (SF)$^{a}$   & Paul George (SF)$^{b}$  & 0.002 \\
        \addlinespace
        \multicolumn{3}{l}{\emph{Different positions}} \\
        Chris Paul (PG)           & Serge Ibaka (PF)        & 0.138 \\
        Courtney Lee (SG)         & Otto Porter Jr.\ (SF)   & 0.300 \\
        LeBron James (SF)         & Stephen Curry (PG)      & 0.002 \\
        \bottomrule
    \end{tabular}
\end{adjustbox}
\end{table}

Positional labels can also hide similarity. Chris Paul, a point guard known for his mid-range game, and Serge Ibaka, a pick-and-pop power forward, each made about a quarter of their field goals in the mid-range, and NESTS does not distinguish their made shots ($p=0.138$); nor does it distinguish the shooting guard Courtney Lee and the small forward Otto Porter Jr., who have almost the same zone profile ($p=0.300$). These pairs come from a screen of 20 cross-position pairs of well-known players with similar binned made-shot maps, of which NESTS rejected $H_0$ for 16. By contrast, James and Curry differ clearly ($p=0.002$): Curry made $49\%$ of his field goals from three and James $17\%$.

\begin{figure}[tbp]
    \centering
    \subfloat[Pairs with $p\le 0.05$: level sets of the made-shot NSKIE surfaces\label{fig:nba-q2-levelset}]{%
        \includegraphics[width=0.74\linewidth]{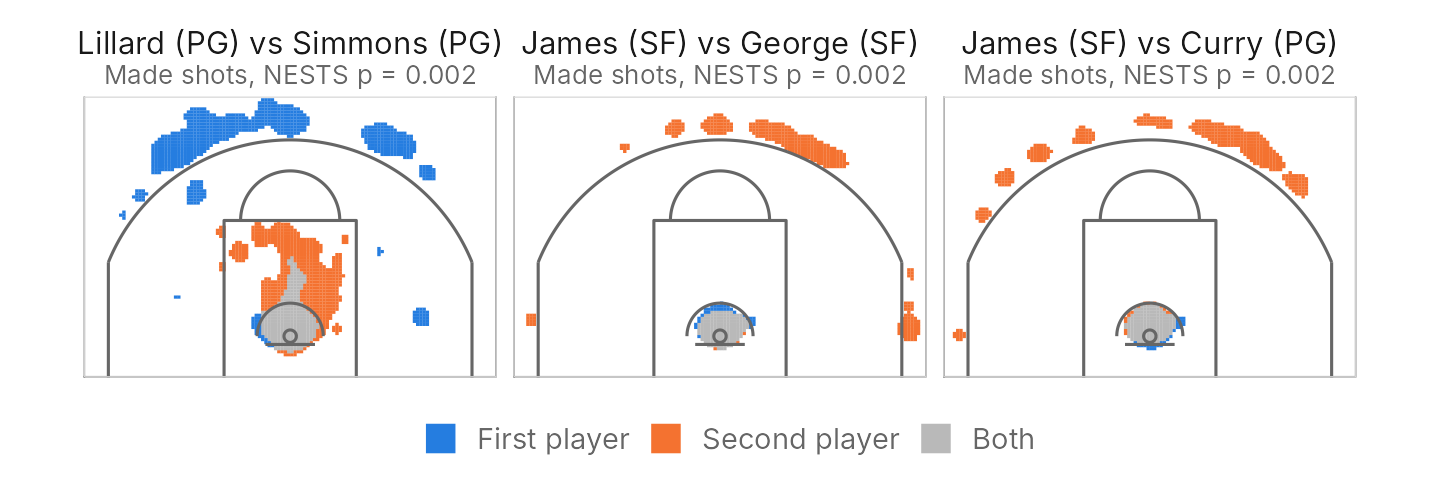}}\\[2pt]
    \subfloat[Pairs with $p>0.05$: made-shot point patterns, first player on top\label{fig:nba-q2-points}]{%
        \includegraphics[width=0.66\linewidth]{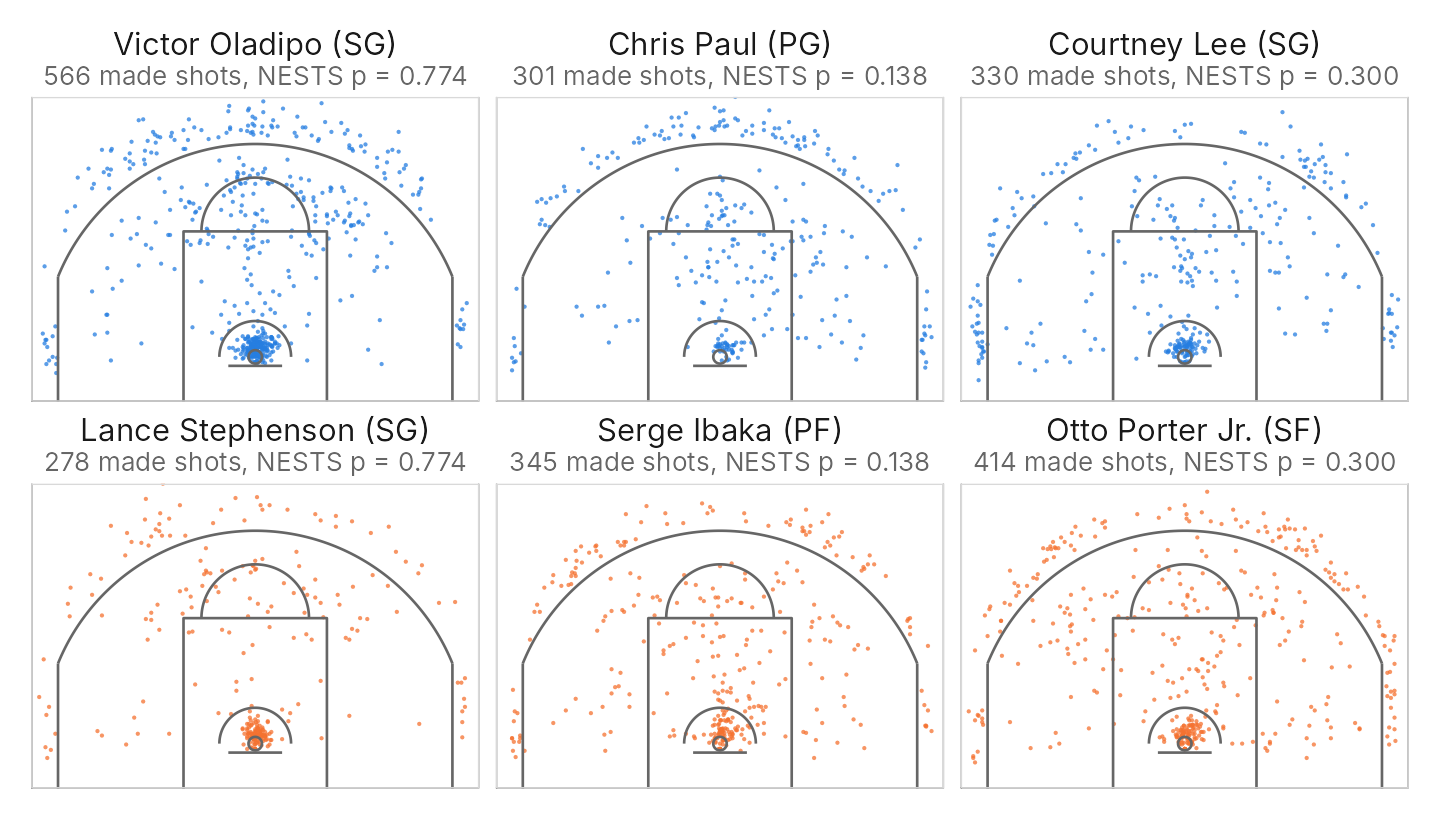}}
    \caption{Made shots of the six pairs in Table~\ref{tab:nba-pairs}. (a) For the three pairs with $p\le 0.05$, each court shows the regions where only the first player's NSKIE surface (blue), only the second player's surface (orange), or both surfaces (grey) exceed the intensity level at which the grey-scale Delta between the two level sets is largest. (b) For the three pairs with $p>0.05$, each column is one comparison.}
    \label{fig:nba-q2}
\end{figure}

Figure~\ref{fig:nba-q2-levelset} shows where the made shots differ for the three rejected pairs. All three share the restricted area (grey), so the differences lie away from the basket. Lillard's made-only regions run along the whole three-point arc and well beyond it, whereas Simmons's fill the lane and the paint outside the restricted area: the rookie scored by driving and posting up and made no three-pointers all season. George's and Curry's made-only regions trace the arc, above the break and in the corners, while James's stand out only in a thin ring around the rim. For the pairs that NESTS does not separate, Figure~\ref{fig:nba-q2-points} shows the made-shot point patterns. Oladipo and Stephenson both score from a dense cluster at the rim with scattered shots in the lane and the mid-range, Stephenson making about half as many shots; Paul and Ibaka spread their makes along the arc and through the mid-range; and Lee and Porter combine finishes at the rim with threes from the wings and both corners. None of these findings is visible from positional labels or box scores, and they bear on lineup fit, play design and scouting.

\subsection{Player development}\label{sec:q3}

\begin{figure}[tbp]
    \centering
    \includegraphics[width=\linewidth]{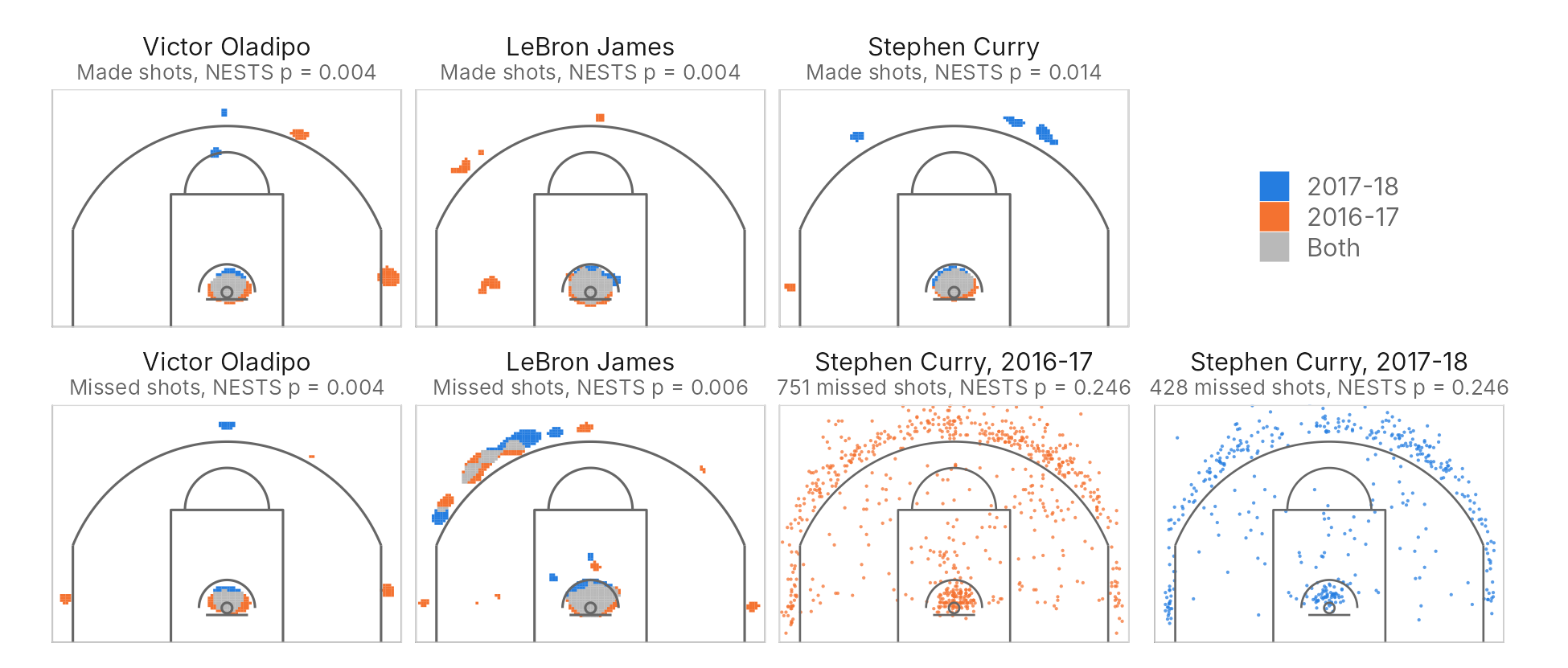}
    \caption{Shots in 2017--2018 versus 2016--2017 for Victor Oladipo, LeBron James and Stephen Curry: made shots (top) and missed shots (bottom). Each level-set map shows the regions where the intensity level at which the grey-scale Delta between the two level sets is largest. The last two panels show Stephen Curry's missed shots in 2016--2017 (orange) and 2017--2018 (blue), for which $p=0.246$. Panel titles give the NESTS $p$-values.}
    \label{fig:nba-q3}
\end{figure}

Q3 asks whether improvement reflects greater efficiency from the same locations or a change in where shots are taken. For each player, let $S_{\mathrm{Made}}^{t}$ and $S_{\mathrm{Miss}}^{t}$ denote the made and missed shot processes in season $t$. We test $H_0: S_{\mathrm{Made}}^{2017-2018} = S_{\mathrm{Made}}^{2016-2017}$ and $H_0: S_{\mathrm{Miss}}^{2017-2018} = S_{\mathrm{Miss}}^{2016-2017}$ for Victor Oladipo, the 2017--2018 Most Improved Player, and two established stars, LeBron James and Stephen Curry. NESTS rejects $H_0$ for five of the six comparisons, the exception being Curry's missed shots ($p=0.246$); the $p$-values are shown in the panel titles of Figure~\ref{fig:nba-q3}. For Oladipo and James, both the made and the missed shot patterns changed, so their improvement was not merely more shots over an unchanged pattern. This matters for coaching: relocated attempts call for sustaining those shot-selection decisions, whereas efficiency gains call for different training priorities.

Figure~\ref{fig:nba-q3} shows where the two seasons differ. Oladipo's 2016--2017 shots reached both corners, the spot-up threes of a secondary scorer; in 2017--2018 the corners disappear from both maps, and his new regions lie at the top of the key, where a primary ball handler pulls up off the dribble. For James and Curry, the made-shot maps show mainly a ring around the rim and a few perimeter patches: a wing three and a baseline jumper reached only by James's 2016--2017 shots, and wing threes above the break reached only by Curry's 2017--2018 shots. James's missed shots differ mainly along one wing beyond the arc, where the regions of the two seasons overlap and shift slightly, and Curry's missed shots look alike in both seasons (last two panels). Season comparisons thus show how players change.

\subsection{Summary}\label{sec:nba-summary}

The NBA applications answer the four questions posed in Section~\ref{data}. For Q1, made and missed shots differ in location for $93\%$ of the 191 players, so shooting success depends on where a shot is taken for nearly every player. For Q2, players at the same position need not share scoring regions (Lillard and Simmons), and players at different positions may (Paul and Ibaka). For Q3, both the made and the missed shot patterns of the Most Improved Player, Oladipo, changed between seasons, whereas NESTS finds no evidence of a change in Curry's missed shots. For Q4, the level-set maps locate each difference on the court. These analyses illustrate the dual role of the proposed method: NESTS provides a formal test of whether two spatial point patterns differ, and the same nonparametric intensity estimates and grey-scale Delta that drive the test show where they differ. Together they turn a single $p$-value into interpretable guidance for shot selection, defensive planning and player evaluation.

\section{Discussion} \label{discussion}

We proposed NESTS, a nonparametric testing framework that combines NSKIE (intensity estimation), the grey-scale Delta metric (image-based discrepancy measurement), and simulation-based testing to assess whether two spatial point processes share the same underlying spatial structure. The simulation studies and NBA application demonstrate that the proposed procedure is effective at detecting differences in spatial patterns, particularly when those differences are localized. Beyond yielding a formal test, the framework provides visual summaries that help interpret where the processes differ.

Several extensions merit further study. First, in applications involving many players, seasons, or pairwise comparisons, multiple testing becomes an important consideration; incorporating error-rate control, such as false discovery rate adjustment, would make the method better suited to large-scale screening problems. Second, the current framework is cross-sectional and does not account for temporal dependence; extending it to longitudinal settings would enable analysis of how spatial patterns evolve over time, for example across seasons or over the course of player development. Third, although the current procedure highlights local discrepancies through intensity maps and contour comparisons, it does not yet provide formal local inference; developing spatial confidence envelopes or related uncertainty measures would strengthen interpretation by identifying where differences are most pronounced and how reliably they are estimated.

Although the motivating application is NBA shot chart data, the framework applies more broadly to spatial event data in sports, such as shot locations in soccer or serve and return placement in tennis. More generally, the proposed approach may be useful whenever the goal is to determine whether two spatial point processes differ and to identify the regions where those differences are concentrated.

\begin{funding}
The work of Lee was partially supported by the National Science Foundation under grants DMS-2210388 and DMS-2515304 GFI. The work of Hu was partially supported by the National Science Foundation under grant SES-2619578.
\end{funding}

\bibliographystyle{spr-ims-nameyear}
\bibliography{refs}

\clearpage
\makeatletter
\begin{center}
{\title@style\title@size Appendix to\\ ``Reading the Court: A Nonparametric Framework for\\ Testing and Localizing Differences in Shot Patterns''\par}
\vspace{1.2em}
{\large Yi-Syuan Yen, Guanyu Hu and Thomas C. M. Lee\par}
\end{center}
\makeatother
\vspace{1em}

This appendix has two goals: (i) to establish the bias, variance, and mean integrated squared
error (MISE) properties of the nearest-neighbor sharpened kernel intensity estimator (NSKIE),
and (ii) to assess the computational efficiency. Appendix A defines the estimator and assumptions,
and Appendix B states the statistical results and their comparison with conventional kernel density
estimation. Appendix C establishes concentration of the empirical pilot and shows that nearest-neighbor
sharpening approximates full-data sharpening; this approximation is the link from the
subsequent full-data analysis to NSKIE itself. Appendix D uses a population (oracle) sharpening
transformation to derive the fourth-order bias mechanism and its variance bound. Appendix E then
controls the additional error and dependence caused by estimating the sharpening map from the
same observations. Appendix F combines the above lemmas to prove the main results for NSKIE.
Appendix G analyzes the computational efficiency, while Appendix H considers evaluation-point edge
correction on fixed interior regions. Appendix I gives the IAE and KL results of the intensity estimation study, Appendix J the perturbation tests on the KIE maps, and Appendix K the figure and tables of the sensitivity analysis.

\begingroup
\renewcommand{\contentsname}{Contents}
\tableofcontents
\endgroup
\addtocontents{toc}{\protect\setcounter{tocdepth}{2}}
\clearpage

\begin{appendix}
\setcounter{figure}{0}\renewcommand{\thefigure}{A\arabic{figure}}
\setcounter{table}{0}\renewcommand{\thetable}{A\arabic{table}}
\numberwithin{equation}{section}\renewcommand{\theequation}{\thesection.\arabic{equation}}
\section{Estimator, notation, and assumptions}\label{app:sec1}
Let $W=[0,L_1]\times[0,L_2]\subset\R^2$ be a fixed rectangle area, and let $X_1,\ldots,X_n$ be independent with common probability density $f$ supported on $W$. (For a point process, this is the normalized intensity model.) For $a>0$, set
\begin{equation}\label{app:eq:kernel}
K_a(v)=(2\pi a^2)^{-1}\exp\{-\|v\|^2/(2a^2)\},\qquad v\in\R^2.
\end{equation}
For each $i$, define $N_k(i)$ to contain $i$ and the $k-1$ closest indices $j\ne i$ to $X_i$ in Euclidean distance. Define $b=h/\sqrt{2}$,
\begin{equation}\label{app:eq:estimator}
\begin{gathered}
\widehat d_{i,k}=\frac{\sum_{j\in N_k(i)}(X_j-X_i)K_b(X_i-X_j)}{\sum_{j\in N_k(i)}K_b(X_i-X_j)},\qquad
\widehat Z_{i,k}=X_i+\widehat d_{i,k},\\[4pt]
\widehat f^S_{h,k}(x)=\frac1n\sum_{i=1}^n K_h(x-\widehat Z_{i,k}).
\end{gathered}
\end{equation}
The nearest-neighbor displacement $\widehat d_{i,k}$ is a kernel-weighted average. In particular, $k=n$ is the full-data sharpening method.

For later use, define the population Gaussian-smoothed density and its empirical full-data counterpart, respectively, by
\[
g_b(y)=\E\{K_b(y-X_1)\}=\int_W K_b(y-z)f(z)\,dz,\qquad
\widehat g_b(y)=\frac1n\sum_{j=1}^n K_b(y-X_j).
\]
Their smoothed score fields are $s_b(y)=\nabla\log g_b(y)$ and $\widehat s_b(y)=\nabla\log\widehat g_b(y)$. The Gaussian pilots use all observations; the nearest-neighbor restriction in \eqref{app:eq:estimator} is applied when computing the sharpening displacement.

For a fixed interior rectangle $D\con\operatorname{int}(W)$, let $\|q\|_{2,D}^2=\int_D q(x)^2\,dx$ and define the mean integrated squared error (MISE) by $\MISE_D(\widehat f)=\E\|\widehat f-f\|_{2,D}^2$. We use $\partial_i$, $\partial_{ij}$, $\nabla$, and $\Delta=\partial_{11}+\partial_{22}$ for differentiation. The notation $D\con U$ means that the closure of $D$ is a compact subset of the interior of $U$; $\partial W$ denotes the boundary of $W$.

\begin{table}[ht]
\centering\small
\caption{Principal notation used in the statistical and computational analysis.}
\begin{tabularx}{\textwidth}{@{}>{\raggedright\arraybackslash}p{0.27\textwidth}X@{}}
\toprule
Symbol & Meaning\\\midrule
$W,\partial W,D,U_0,U_1$ & Observation rectangle, its boundary, fixed interior evaluation rectangle, and nested interior neighborhoods $D\con U_0\con U_1\con\operatorname{int}(W)$.\\
$X_i,f,n$ & Independent observations, their common density, and the sample size.\\
$K_a,h,b$ & Bivariate Gaussian kernel at scale $a$; final and pilot bandwidths, $b=h/\sqrt2$.\\
$k,N_k(i)$ & Number of neighbors and the $k$ nearest indices to $X_i$, including $i$.\\
$\widehat d_{i,k},\widehat Z_{i,k}$ & Nearest-neighbor sharpening displacement and resulting location $X_i+\widehat d_{i,k}$.\\
$\widehat f^S_{h,k}$ & Proposed nearest-neighbor sharpened kernel estimator in \eqref{app:eq:estimator}.\\
$g_b,\widehat g_b$ & Population Gaussian-smoothed density and the pilot density.\\
$s_b,\widehat s_b$ & Population and empirical smoothed scores, $\nabla\log g_b$ and $\nabla\log\widehat g_b$.\\
$t$ & Auxiliary displacement scale, introduced at the start of Appendix C.\\
$\widehat d^{\mathrm{all}},\widehat f^{\mathrm{all}}_{S,h}$ & Full-data sharpening displacement and associated empirical sharpened estimator.\\
$T_b,p_b,\widehat f_h^{\mathrm{or}}$ & Population sharpening map (oracle transformation), density of transported observations, and oracle sharpened estimator (Appendix D).\\
$\chi,Q_h$ & Smooth interior cutoff and Gaussian-envelope function (Appendix C).\\
$G_{n,A},T_{n,A}$ & High-probability events controlling the pilot and nearest-neighbor approximation.\\
$q_b,\delta_i,r_i$ & Centered score kernel, empirical score error, and ratio remainder (Appendix E).\\
$A_h,V_n,G_h$ & Two-index V-statistic kernel, the V-statistic, and its first projection (Appendix E).\\
$B_f,f_i,\Delta$ & Fourth-order bias coefficient; $f_i=\partial_i f$ and the Laplacian $\partial_{11}+\partial_{22}$.\\
$\|\cdot\|_{2,D},\MISE_D$ & $L^2(D)$ norm and mean integrated squared error over $D$.\\
$T_{\mathrm{NS}},T_{\mathrm{all}}$ & Operation counts for exact nearest-neighbor sharpening and direct full-data sharpening (Appendix G).\\
$e_h,\widehat f^{V}_{S,h,k},\Phi$ & Evaluation-point correction factor, corrected estimator, and standard normal cdf (Appendix H).\\
\bottomrule
\end{tabularx}
\end{table}

We impose the following assumptions:
\begin{description}
\item[(A1) Sampling.] The observations $X_1,\ldots,X_n$ are independent and identically distributed with density $f$.
\item[(A2) Kernel.] Both the final estimate and the sharpening pilot use the symmetric bivariate Gaussian kernel $K_a$ in \eqref{app:eq:kernel}.
\item[(A3) Density regularity.] The density $f$ admits a $C^8$ extension to an open neighborhood of $W$, where $C^8$ denotes the class of functions with continuous partial derivatives up to order eight. Furthermore, there exist constants $0<c_f\le C_f<\infty$ such that
\[ c_f\le f(y)\le C_f,\qquad y\in W.\]
The smooth-extension condition does not require the zero extension of $f$---obtained by setting $f(y)=0$ outside $W$---to be continuous across the boundary $\partial W$.
\item[(A4) Bandwidth.] The bandwidth $h=h_n\downarrow0$ is deterministic, and $nh^8/\log n\to\infty$.
\item[(A5) Nearest-neighbor approximation.] The neighborhood size satisfies $1\le k=k_n\le n$ and $k/(nh^2\log n)\to\infty$.
\end{description}
The smoothness condition (A3) implies that the Hessian entries of $f$ are continuous and square-integrable on the bounded window $W$. Likewise, (A4) implies the classical bandwidth requirements $h\to0$ and $nh^2\to\infty$.

Condition (A5) is sufficient, but not necessary, for negligibly small error from restricting the Gaussian pilot to the $k$ nearest observations. It permits $k/n\to0$: for example, $h=n^{-1/10}$ and $k=\lceil n^{9/10}\rceil$ satisfy (A4)--(A5). Because $k\le n$, (A5) also implies $h^2\log n\to0$. A fixed positive fraction $k=\lceil\rho n\rceil$, $0<\rho\le1$, is covered when (A4) holds and $h^2\log n\to0$; in particular, this is the case for $h\asymp n^{-1/10}$.

\section{Main theorem and the comparison to KDE}\label{app:sec2}
This section states the interior fourth-order bias expansion, uniform pointwise variance bound, and MISE bound for NSKIE (Theorem B.1). It then compares the resulting rate with that of an optimized conventional Gaussian kernel density estimator (KDE) (Corollary B.1). The proofs appear in Appendices C--F.
\begin{apptheorem}[Interior bias, variance, and MISE]\label{app:thm:main}
Under (A1)--(A5), for every fixed closed rectangle $D\con\operatorname{int}(W)$, the following statements give, respectively, the fourth-order bias expansion, the uniform pointwise variance bound, and the MISE upper bound:
\begin{align}
\sup_{x\in D}|\E\fS(x)-f(x)-h^4B_f(x)|&=o(h^4),\label{app:eq:bias}\\
\sup_{x\in D}\Var\{\fS(x)\}&=O\big((nh^2)^{-1}\big),\label{app:eq:variance}\\
\MISE_D(\fS)&\le C_D\left(h^8+\frac1{nh^2}+\frac1{n^2h^6}\right).\label{app:eq:mise}
\end{align}
Here $f_i=\partial_i f$, and $C_D$ denotes a finite positive constant that may depend on $f$. The fourth-order bias coefficient in \eqref{app:eq:bias} is
\begin{equation}\label{app:eq:Bf}
B_f(x)=-\frac14\Delta^2 f(x)+\frac18\nabla\cdot\left\{\frac{\Delta f(x)}{f(x)}\nabla f(x)\right\}
+\frac18\sum_{i,j=1}^{2}\partial_{ij}\left\{\frac{f_i(x)f_j(x)}{f(x)}\right\}.
\end{equation}
\end{apptheorem}
\begin{remarkstar}[Bandwidth rate from the MISE bound]
Consider the leading-term proxy $J_n(h)=C_1h^8+C_2/(nh^2)$ for fixed $C_1,C_2>0$. Solving $J_n'(h)=8C_1h^7-2C_2/(nh^3)=0$ yields $h=(C_2/(4C_1n))^{1/10}\asymp n^{-1/10}$. At this rate, $h^8\asymp(nh^2)^{-1}\asymp n^{-4/5}$, while $(n^2h^6)^{-1}=O(n^{-7/5})=o(n^{-4/5})$; hence the MISE bound is $O(n^{-4/5})$.
\end{remarkstar}
\begin{appcorollary}[Asymptotic improvement over an optimized conventional KDE]\label{app:cor:kde}
In addition to (A1)--(A5), assume
\begin{equation}\label{app:eq:kde-cond}
\int_D\{\Delta f(x)\}^2\,dx>0.
\end{equation}
For $\widehat f^K_a(x)=n^{-1}\sum_i K_a(x-X_i)$ and a deterministic bandwidth $a\to0$, $na^2\to\infty$,
\begin{equation}\label{app:eq:kde-mise}
\MISE_D(\widehat f^K_a)=\frac{a^4}{4}\int_D(\Delta f)^2\,dx+\frac1{4\pi na^2}\int_D f\,dx+o\left(a^4+\frac1{na^2}\right).
\end{equation}
Minimizing these two positive leading terms yields $a_*\asymp n^{-1/6}$ and $\MISE_D(\widehat f^K_{a_*})\asymp n^{-2/3}$. For $h\asymp n^{-1/10}$ satisfying (A5),
\begin{equation}\label{app:eq:ratio}
\frac{\MISE_D(\fS)}{\MISE_D(\widehat f^K_{a_*})}=O(n^{-2/15})\longrightarrow0.
\end{equation}
\end{appcorollary}
\section{High-probability localization and nearest-neighbor approximation}\label{app:sec3}
This section establishes two tools for connecting NSKIE to full-data Gaussian sharpening. Lemma C.1 controls the empirical pilot denominator and sharpening displacements with high probability; Lemma C.2 shows that omitting observations outside the $k$ nearest neighbors has a negligible effect, simultaneously over all sample indices. These results allow Appendices D--F to analyze the full-data estimator before transferring the conclusions to NSKIE.

Set $t=b^2=h^2/2$. The full-data sharpening displacement at $y$ is
\[
\ddAll(y)=\frac{\sum_{j=1}^n(X_j-y)K_b(y-X_j)}{\sum_{j=1}^nK_b(y-X_j)}=t\widehat s_b(y),
\]
where the last identity follows by differentiating the Gaussian kernel.
\begin{applemma}[Pilot concentration and bounded shifts]\label{app:lem:concentration}
Under (A1)--(A4), for each fixed $A>0$, an event $G_{n,A}$ with $\Prb(G_{n,A}^c)=O(n^{-A})$ exists such that simultaneously
\begin{equation}\label{app:eq:pilot-bounds}
\inf_{y\in W}\widehat g_b(y)\ge c_0,\qquad
\sup_{y\in W}\frac{n^{-1}\sum_{j=1}^n\|X_j-y\|K_b(y-X_j)}{\widehat g_b(y)}\le C_0b,
\end{equation}
where $c_0,C_0>0$ are independent of $n$. Consequently the full-pilot displacement satisfies $\sup_{y\in W}\|\ddAll(y)\|\le C_0b$, and the oracle displacement $ts_b(y)$ also has norm at most $C_0b$. On each compact interior $U_1$, $s_b$ and its derivatives through the orders used below are uniformly bounded.
\end{applemma}
\begin{proof}
Write
\[
M_b(y)=\E\{\|X-y\|K_b(y-X)\},\qquad
\widehat M_b(y)=n^{-1}\sum_{j=1}^n\|X_j-y\|K_b(y-X_j).
\]
For all sufficiently small $b$ and all $y\in W$, a Gaussian ball of radius $b$ centered at $y$ has an intersection with the rectangle of area at least $cb^2$. Since $f\ge c_f$ on $W$, there is a fixed $c_1>0$ with
\[
\inf_{y\in W}g_b(y)\ge c_1,\qquad \sup_{y\in W}M_b(y)\le Cb.
\]
The second bound follows by integrating $\|u\|K_b(u)$ over $\R^2$. Uniformly in $y,z\in W$, elementary Gaussian differentiation gives
\begin{equation}\label{app:eq:pilot-envelope}
\begin{gathered}
|K_b(y-z)|\le Cb^{-2},\qquad \|\nabla_yK_b(y-z)\|\le Cb^{-3},\\
\|y-z\|K_b(y-z)\le Cb^{-1},\qquad \Lip_y\{\|y-z\|K_b(y-z)\}\le Cb^{-2}.
\end{gathered}
\end{equation}
Moreover, $\sup_y\Var\{K_b(y-X)\}\le Cb^{-2}$ and $\sup_y\Var\{\|y-X\|K_b(y-X)\}\le C$. Bernstein's inequality therefore implies, for fixed $0<\varepsilon<c_1/4$ and suitably large constant $C_2$,
\[
\sup_{y\in W}\Prb\{|\widehat g_b(y)-g_b(y)|>\varepsilon\}\le2e^{-cnb^2},\qquad
\sup_{y\in W}\Prb\{|\widehat M_b(y)-M_b(y)|>C_2b\}\le2e^{-cnb^2}.
\]
Indeed the first exponent is bounded below by $cn\varepsilon^2/(b^{-2}+b^{-2}\varepsilon)$ and the second by $cnb^2/(1+b^{-1}b)$. Choose a rectangular net of mesh $c_*b^3$, where $c_*$ depends only on the fixed thresholds. It contains $O(b^{-6})$ points. The Lipschitz bounds in \eqref{app:eq:pilot-envelope}, valid also for the expectations, allow the bounds at the net points to extend to all $y\in W$, after decreasing the thresholds by a fixed factor. Hence
\begin{equation}\label{app:eq:net}
\Prb\left\{\inf_W\widehat g_b<c_1/2\ \text{or}\ \sup_W\widehat M_b>C_3b\right\}
\le Cb^{-6}\exp(-cnb^2).
\end{equation}
Under (A4), $nb^2/\log n\to\infty$ and $b^{-1}=O(n^{1/8})$; thus \eqref{app:eq:net} is $O(n^{-A})$ for every fixed $A$. On its complement, $\widehat M_b/\widehat g_b\le2C_3b/c_1$. This is the norm of the empirical mean-shift displacement bounded above by an absolute weighted first moment. The oracle bound follows from $M_b/g_b\le Cb$. Finally, on a fixed interior rectangle, the zero-extension convolution $g_b$ differs in each derivative up to order six from the convolution with a smooth extension of $f$ by $O(e^{-c/b^2})$. The latter admits the ordinary heat-kernel expansion, so all derivatives of $s_b$ used below are uniformly bounded.
\end{proof}
\begin{applemma}[Approximation by $k$-nearest-neighbor sharpening]\label{app:lem:knn}
Under (A1)--(A5), define the full-data sharpened estimator by
\[
\widehat f^{\mathrm{all}}_{S,h}(x)=\frac1n\sum_{i=1}^nK_h\big(x-X_i-\ddAll(X_i)\big).
\]
For every fixed $A>0$, there is an event $T_{n,A}$ such that
\begin{equation}\label{app:eq:knn-event}
\Prb(T_{n,A}^c)=O(n^{-A}),\qquad
\max_{1\le i\le n}\|\widehat d_{i,k}-\ddAll(X_i)\|\le n^{-A}\quad\text{on }T_{n,A}.
\end{equation}
Moreover, with $\Delta_n(x)=\widehat f^S_{h,k}(x)-\fAll(x)$, for every fixed interior rectangle $D\con\operatorname{int}(W)$,
\begin{align}
\sup_{x\in D}\E|\Delta_n(x)|^2&=O(n^{-A}),\label{app:eqtag14}\\
\E\|\Delta_n\|_{2,D}^2=\E\int_D|\Delta_n(x)|^2\,dx&=O(n^{-A}).\label{app:eqtag15}
\end{align}
Thus the two estimators are arbitrarily close at polynomial rates in pointwise and integrated mean-square difference.
\end{applemma}
\begin{proof}
Fix $A>0$ and choose $B>A+2$. We construct an event on which the maximal displacement difference is at most $n^{-B}$ and whose complement has probability $O(n^{-B})$. The stronger exponent $B$ will absorb the bandwidth factors in the mean-square bounds.

\textit{Step 1: All observations within a Gaussian-tail radius are retained.}
Choose a fixed $L>2B+2$ and set $r_n=b\sqrt{L\log n}$. By (A5) and $k\le n$, we have $b^2\log n\to0$, hence $r_n\to0$. For each $i$, put
\[
N_i(r_n)=\sum_{j\ne i}\indic\{\|X_j-X_i\|<r_n\}.
\]
Conditional on $X_i=y$, the count is binomial with mean
\[
\mu_i(y)=(n-1)\Prb\{\|X-y\|<r_n\}\le Cnr_n^2=Cnb^2L\log n=o(k),
\]
uniformly in $y\in W$, by (A3) and (A5). For all sufficiently large $n$, the binomial Chernoff bound yields
\[
\sup_{y\in W}\Prb\{N_i(r_n)\ge k\mid X_i=y\}
\le\left(\frac{eCnb^2L\log n}{k}\right)^k\le2^{-k}.
\]
By (A4)--(A5), $nb^2\to\infty$ and $k/(nb^2\log n)\to\infty$, so $k/\log n\to\infty$. A union bound therefore shows that the event
\[
R_n=\bigcap_{i=1}^n\{N_i(r_n)<k\}\quad\text{satisfies}\quad
\Prb(R_n^c)\le n2^{-k}=O(n^{-B}).
\]
On $R_n$, every index $j$ with $\|X_j-X_i\|<r_n$ belongs to $N_k(i)$; this includes $i$ by the definition of the neighborhood.

\textit{Step 2: The omitted Gaussian-weighted sums are negligible.}
Define the full-data and truncated sums using the same normalization,
\[
\begin{aligned}
D_i&=\frac1n\sum_{j=1}^nK_b(X_i-X_j),&
D_{i,k}&=\frac1n\sum_{j\in N_k(i)}K_b(X_i-X_j),\\
M_i&=\frac1n\sum_{j=1}^n(X_j-X_i)K_b(X_i-X_j),&
M_{i,k}&=\frac1n\sum_{j\in N_k(i)}(X_j-X_i)K_b(X_i-X_j).
\end{aligned}
\]
Write $R_W=\diam(W)$. Every omitted index has $\|X_j-X_i\|\ge r_n$ on $R_n$, so the Gaussian-tail bound gives, simultaneously for all $i$,
\begin{equation}\label{app:eq:tail-sums}
\begin{aligned}
0\le D_i-D_{i,k}&\le(2\pi b^2)^{-1}e^{-r_n^2/(2b^2)}=Cb^{-2}n^{-L/2},\\
\|M_i-M_{i,k}\|&\le R_W(D_i-D_{i,k})\le CR_Wb^{-2}n^{-L/2}.
\end{aligned}
\end{equation}
Let $G_{n,B}$ be the event of Lemma C.1, so that $\Prb(G_{n,B}^c)=O(n^{-B})$ and $D_i=\widehat g_b(X_i)\ge c_0$. Assumption (A4) implies $b^{-2}=O(n^{1/4})$, and our choice of $L$ ensures that $b^{-2}n^{-L/2}=o(1)$. Consequently, on $R_n\cap G_{n,B}$, for all sufficiently large $n$,
\[
D_{i,k}\ge c_0/2,\qquad \|M_i\|\le R_WD_i.
\]
Using the identity
\[
\frac{M_{i,k}}{D_{i,k}}-\frac{M_i}{D_i}
=\frac{M_{i,k}-M_i}{D_{i,k}}+\frac{M_i(D_i-D_{i,k})}{D_iD_{i,k}},
\]
we obtain
\[
\max_i\|\widehat d_{i,k}-\ddAll(X_i)\|\le Cb^{-2}n^{-L/2}\le n^{-B}
\]
for all sufficiently large $n$. Thus $E_B:=R_n\cap G_{n,B}$ satisfies
\[
\Prb(E_B^c)=O(n^{-B}),\qquad \max_i\|\widehat d_{i,k}-\ddAll(X_i)\|\le n^{-B}\quad\text{on }E_B.
\]
Taking $T_{n,A}=E_B$ proves \eqref{app:eq:knn-event}.

\textit{Step 3: Pointwise and integrated mean-square differences.}
For the bivariate Gaussian kernel, scaling and the mean-value theorem give
\[
\|\nabla K_h\|_\infty\le Ch^{-3},\qquad \|\nabla K_h\|_{2,\R^2}\le Ch^{-2},
\]
and hence, for arbitrary $u,v\in\R^2$,
\[
\begin{gathered}
\sup_x|K_h(x-u)-K_h(x-v)|\le Ch^{-3}\|u-v\|,\\
\|K_h(\cdot-u)-K_h(\cdot-v)\|_{2,\R^2}\le Ch^{-2}\|u-v\|.
\end{gathered}
\]
Applying these inequalities term by term to the two estimators, on $E_B$ we have
\[
\sup_x|\Delta_n(x)|\le Ch^{-3}n^{-B},\qquad
\|\Delta_n\|_{2,D}\le Ch^{-2}n^{-B}.
\]
On the complementary event, both estimators remain averages of nonnegative translated Gaussian kernels. Thus, deterministically,
\[
\sup_x|\Delta_n(x)|\le2\|K_h\|_\infty\le Ch^{-2},\qquad
\|\Delta_n\|_{2,D}\le2\|K_h\|_{2,\R^2}\le Ch^{-1}.
\]
Splitting expectations over $E_B$ and $E_B^c$ gives
\begin{equation}\label{app:eq:knn-second}
\begin{aligned}
\sup_{x\in D}\E|\Delta_n(x)|^2&\le C\big(h^{-6}n^{-2B}+h^{-4}n^{-B}\big),\\
\E\|\Delta_n\|_{2,D}^2&\le C\big(h^{-4}n^{-2B}+h^{-2}n^{-B}\big).
\end{aligned}
\end{equation}
Finally, (A4) implies $h^{-q}=O(n^{q/8})$ for each fixed $q>0$. Thus the right-hand sides in \eqref{app:eq:knn-second} are bounded by $C(n^{3/4-2B}+n^{1/2-B})$ and $C(n^{1/2-2B}+n^{1/4-B})$, respectively. Since $B>A+2$, both are $O(n^{-A})$, establishing \eqref{app:eqtag14} and \eqref{app:eqtag15}.
\end{proof}
\section{Population sharpening transformation and fourth-order bias}\label{app:sec4}
We first analyze an idealized (oracle) sharpening transformation based on the unknown population Gaussian-smoothed density $g_b$. Because this population-based transformation is deterministic, the transformed observations remain independent under (A1). This allows us to establish the fourth-order bias expansion and variance bound without the additional dependence introduced by estimating the sharpening map. Appendix E then accounts for this dependence in the empirical sharpening estimator. With $t=b^2$ and $s_b=\nabla\log g_b$, define
\begin{equation}\label{app:eq:oracle}
T_b(y)=y+ts_b(y),\qquad
\widehat f_h^{\mathrm{or}}(x)=\frac1n\sum_{i=1}^nK_h\{x-T_b(X_i)\}.
\end{equation}
To control boundary effects in the theoretical analysis, let $D$ be a fixed closed rectangle contained in the interior of $W$. Choose open rectangles $U_0$ and $U_1$ such that
\[
D\con U_0\con U_1\con\operatorname{int}(W),
\]
where $\con$ denotes compact containment.
\begin{applemma}[Oracle pointwise expansion and variance]\label{app:lem:oracle}
Under (A1)--(A4), uniformly for $x\in D$,
\begin{align}
\E\fOr(x)&=f(x)+h^4B_f(x)+O(h^6),\label{app:eq:oracle-bias}\\
\Var\{\fOr(x)\}&\le C/(nh^2),\label{app:eq:oracle-variance}
\end{align}
with $B_f$ in \eqref{app:eq:Bf}.
\end{applemma}
\begin{proof}
Put $t=b^2=h^2/2$ and fix nested convex rectangles
$D\con U_0\con U_1\con\operatorname{int}(W)$.
Extend $f$ to a compactly supported $C^8$ function agreeing with it
near $\overline U_1$. Gaussian tails make the difference between the
corresponding convolutions, with any of the derivatives used below,
$O(e^{-c/t})$ on $U_1$. The Gaussian heat expansion consequently gives
\[
\left\|g_b-f-\frac t2\Delta f-\frac{t^2}{8}\Delta^2f\right\|_{C^2(U_1)}
\le Ct^3,\qquad
\left\|g_b-f-\frac t2\Delta f\right\|_{C^4(U_1)}\le Ct^2.
\]
For $u=\nabla\log f$ and $v=\tfrac12\nabla(\Delta f/f)$, positivity of
$f$ and (A3) therefore imply
\begin{equation}\label{app:eq:score-expansion}
T_b(y)=y+tu(y)+t^2v(y)+O_{C^3(U_1)}(t^3),\qquad
\|DT_b-I\|_{C^0(U_1)}\le Ct.
\end{equation}
Here $O_{C^j(U)}(t^q)$ means a uniform $O(t^q)$ bound on all
spatial derivatives through order $j$ on $U$.
Convexity and $\|DT_b-I\|<1/2$ imply injectivity on $U_1$.
Because $\sup_{U_1}\|T_b-\mathrm{id}\|=O(t)$ and
$\overline U_0\subset U_1$, the contraction
$y\mapsto z-\{T_b(y)-y\}$ on a fixed ball around each $z\in\overline U_0$
provides an inverse $S_t$ on a neighborhood of $\overline U_0$.
The inverse-function derivative identities and (A3) give
$\|S_t\|_{C^4}\le C$ there. With $w=Du\,u-v$, substitution of
$S_t^{(2)}(z)=z-tu(z)+t^2w(z)$ into \eqref{app:eq:score-expansion} yields
$\|T_b\circ S_t^{(2)}-\mathrm{id}\|_{C^3(U_0)}\le Ct^3$.
Composing with $S_t$, and using its uniform $C^4$ bound, proves
\begin{equation}\label{app:eq:inverse}
S_t(z)=z-tu(z)+t^2\{Du(z)u(z)-v(z)\}
+O_{C^3(U_0)}(t^3).
\end{equation}

By Lemma~\ref{app:lem:concentration},
$\sup_{y\in W}\|T_b(y)-y\|\le Cb$; hence, for sufficiently small $b$,
every preimage in $W$ of a point in $U_0$ lies in $U_1$.
The density $p_b$ of $T_b(X_1)$ thus satisfies
$p_b(z)=f\{S_t(z)\}\det DS_t(z)$ on $U_0$.
From \eqref{app:eq:inverse}, Taylor expansion in $C^2(U_0)$ gives
\[
\begin{aligned}
f(S_t)&=f-t\nabla f^{\mathsf T}u
+t^2\{\nabla f^{\mathsf T}w+\tfrac12u^{\mathsf T}D^2f\,u\}
+O_{C^2}(t^3),\\
\det DS_t&=1-t\diver u
+t^2\{\diver w+\det Du\}+O_{C^2}(t^3).
\end{aligned}
\]
The determinant identity uses dimension two; both remainders are
uniform by the $C^3$ inverse expansion and (A3).
Multiplying and collecting derivatives yields
\[
\begin{aligned}
p_b&=f-t\diver(fu)
+t^2\left\{-\diver(fv)+\frac12\sum_{i,j=1}^2
\partial_{ij}(fu_iu_j)\right\}+O_{C^2(U_0)}(t^3)\\
&=f-t\Delta f+\frac{t^2}{2}\left[-\Delta^2f
+\diver\left\{\frac{\Delta f}{f}\nabla f\right\}
+\sum_{i,j=1}^2\partial_{ij}\left\{\frac{f_if_j}{f}\right\}\right]
+O_{C^2(U_0)}(t^3).
\end{aligned}
\]
In the first line the coefficient identity follows directly from
$w=Du\,u-v$; equivalently, it follows by testing the pushforward against
a smooth compactly supported function and integrating by parts.

For $x\in D$, the contribution to $(K_h*p_b)(x)$ from $U_0^c$ is
$O(h^{-2}e^{-c/h^2})$. Gaussian convolution of the local expansion,
using $t=h^2/2$ and the bounded derivatives ensured by (A3), gives
\[
\begin{aligned}
(K_h*p_b)(x)={}&f(x)-t\Delta f(x)+\frac{h^2}{2}\Delta f(x)
+\frac{h^4}{8}\Delta^2 f(x)-\frac{th^2}{2}\Delta^2f(x)\\
&+\frac{t^2}{2}\left[-\Delta^2f
+\diver\left\{\frac{\Delta f}{f}\nabla f\right\}
+\sum_{i,j=1}^2\partial_{ij}\left\{\frac{f_if_j}{f}\right\}\right](x)
+O(h^6).
\end{aligned}
\]
The $h^2$ terms cancel, and the $h^4$ coefficient is precisely $B_f$
in \eqref{app:eq:Bf}, proving \eqref{app:eq:oracle-bias} since $(K_h*p_b)(x)=\E\fOr(x)$.
Finally, $\|T_b(y)-y\|\le Cb$ and Gaussian tail bounds imply
$\E K_h\{x-T_b(X_1)\}^2\le Ch^{-2}$ uniformly on $D$.
The oracle summands are independent, proving \eqref{app:eq:oracle-variance}.
\end{proof}

\section{The common empirical pilot and a two-index V-statistic}\label{app:sec5}
This section accounts for the additional randomness and dependence caused by estimating the sharpening map from the same observations used in the final kernel estimator. Lemma E.1 controls the empirical score error while accounting for each observation's contribution to its own pilot estimate; Lemma E.2 bounds the leading two-index V-statistic dependence term; and Lemma E.3 controls the remaining Taylor and ratio errors. Together they connect the oracle calculation of Appendix D to the empirical full-data estimator used in Appendix F.

Define the centered score kernel
\begin{equation}\label{app:eq:q}
q_b(y,z)=\frac{\nabla K_b(y-z)-s_b(y)K_b(y-z)}{g_b(y)},\qquad
\E_Zq_b(y,Z)=0\quad(y\in W),
\end{equation}
where $Z\sim f$. For each $i$, define $\delta_i=\widehat s_b(X_i)-s_b(X_i)$; all Gaussian pilot denominators are strictly positive. The conditional moment bounds below are needed only for $X_i\in U_1$.

Let a smooth cutoff function $\chi\in C_c^\infty(U_1)$ satisfying $\chi=1$ on $U_0$ and $0\le\chi\le1$.
\begin{applemma}[Conditional moment bounds for score estimation errors]\label{app:lem:score}
Under (A1)--(A4), the following decomposition of the empirical score error is
\begin{equation}\label{app:eq:delta}
\delta_i=\frac1n\sum_{j=1}^nq_b(X_i,X_j)+r_i,\qquad
r_i=-\frac{\widehat g_b(X_i)-g_b(X_i)}{\widehat g_b(X_i)}\cdot\frac1n\sum_{j=1}^nq_b(X_i,X_j).
\end{equation}
For any fixed $A>0$, let $\indic_{G_{n,A}}$ denote the indicator of the high-probability event $G_{n,A}$ from Lemma C.1: it equals 1 when this event occurs and 0 otherwise. On $G_{n,A}$, the empirical pilot $\widehat g_b$ is bounded away from zero on $W$. Uniformly for $y\in U_1$, conditional on $X_i=y$, the following moment bounds hold:
\begin{equation}\label{app:eq:score-moments}
\E[\|\delta_i\|^4\indic_{G_{n,A}}\mid X_i=y]\le\frac{C}{n^2b^8},\qquad
\E[\|r_i\|^2\indic_{G_{n,A}}\mid X_i=y]\le\frac{C}{n^2b^6}.
\end{equation}
\end{applemma}
\begin{proof}
Abbreviate $g=g_b(y)$, $s=s_b(y)$, $\widehat g=\widehat g_b(y)$ and $Q=n^{-1}\sum_jq_b(y,X_j)$. Direct algebra gives $\widehat s_b(y)-s=(g/\widehat g)Q$, which yields \eqref{app:eq:delta}. Uniformly on $U_1$, $g$ is bounded below and $s$ is bounded. Gaussian changes of variables give
\begin{equation}\label{app:eq:score-envelope}
\begin{gathered}
\E\|q_b(y,Z)\|^2\le Cb^{-4},\qquad \E\|q_b(y,Z)\|^4\le Cb^{-10},\\
\E K_b(y-Z)^2\le Cb^{-2},\qquad \E K_b(y-Z)^4\le Cb^{-6}.
\end{gathered}
\end{equation}
Conditional on $X_i=y$, write $Q=n^{-1}q_b(y,y)+n^{-1}\sum_{j\ne i}q_b(y,X_j)$. By (A1), the $j\ne i$ terms are conditionally independent and centered. The first term corresponds to the observation $X_i$ contributing to its own pilot estimate; once $X_i=y$ is fixed, this self-observation term is deterministic and satisfies $\|q_b(y,y)\|=\|s_b(y)\|K_b(0)/g_b(y)\le Cb^{-2}$, since $\nabla K_b(0)=0$. Expanding fourth moments (or applying Rosenthal's inequality coordinatewise) yields
\begin{equation}\label{app:eq:fourth-Q}
\E[\|Q\|^4\mid X_i=y]\le C\left(\frac1{n^2b^8}+\frac1{n^3b^{10}}+\frac1{n^4b^8}\right)\le\frac{C}{n^2b^8},
\end{equation}
using $nb^2\to\infty$. Likewise, putting $Z=\widehat g_b(y)-g_b(y)$ and retaining the self-observation $\{K_b(0)-g_b(y)\}/n$, $\E(|Z|^4\mid X_i=y)\le C/(n^2b^4)$. On $G_{n,A}$, $\widehat g\ge c_0$, so $\|\delta_i\|\le C\|Q\|$ and $\|r_i\|\le C|Z|\|Q\|$. H\"older's inequality, \eqref{app:eq:fourth-Q}, and the fourth moment of $Z$ prove \eqref{app:eq:score-moments}.
\end{proof}

Let $Y\sim f$ be an independent draw. For $x\in D$ and $y,z\in W$, define
\begin{align}
A_h(x;y,z)&=-t\,\chi(y)\nabla K_h\{x-T_b(y)\}^{\mathsf T}q_b(y,z),\label{app:eq:A-kernel}\\
V_n(x)&=\frac1{n^2}\sum_{i,j=1}^nA_h(x;X_i,X_j),\qquad
G_h(x,z)=\E_YA_h(x;Y,z).\label{app:eq:Vn}
\end{align}
\begin{applemma}[Pointwise Hoeffding bounds for the dependence term]\label{app:lem:hoeffding}
Under (A1)--(A4), uniformly in $x\in D$,
\begin{equation}\label{app:eq:hoeffding-bound}
\E V_n(x)^2\le C\left(\frac1{nh^2}+\frac1{n^2h^4}\right),\qquad
|\E V_n(x)|\le\frac{C}{nh^2}.
\end{equation}
The same bounds hold for the integrated squared norm and $\|\E V_n\|_{2,D}$, respectively, with changed constants.
\end{applemma}
\begin{proof}
Fix $x\in D$ and abbreviate $A(y,z)=A_h(x;y,z)$. By \eqref{app:eq:q}, $\E_ZA(y,Z)=0$ for every $y\in W$: outside $\supp\chi$, the kernel $A$ vanishes. Hence $\E A(X_1,X_2)=0$. Put $a(y)=\chi(y)f(y)/g_b(y)$ and $G(z)=\E_YA(Y,z)$. Integration by parts in $y$ is legitimate without boundary terms because $a$ has compact support in $U_1$; it yields
\begin{equation}\label{app:eq:G-integration}
\begin{aligned}
G(z)={}&t\int\diver_y[a(y)\nabla K_h\{x-T_b(y)\}]K_b(y-z)\,dy\\
&+t\int a(y)\nabla K_h\{x-T_b(y)\}^{\mathsf T}s_b(y)K_b(y-z)\,dy.
\end{aligned}
\end{equation}
All derivatives of $a$ and $T_b$ that appear here are bounded on the fixed support of $\chi$, and $\|T_b(y)-y\|\le Cb$. The bounds $\|\nabla K_h(v)\|\le Ch^{-3}e^{-c\|v\|^2/h^2}$ and $\|D^2K_h(v)\|\le Ch^{-4}e^{-c\|v\|^2/h^2}$ imply
\[
|G(z)|\le Ct(h^{-4}+h^{-3})\int e^{-c\|x-y\|^2/h^2}K_b(y-z)\,dy
\le Ch^{-2}e^{-c'\|x-z\|^2/h^2}.
\]
The last inequality follows from Gaussian convolution with $b=h/\sqrt2$. As $f\le C_f$,
\begin{equation}\label{app:eq:G-moment}
\E G(X_1)^2\le Ch^{-4}\int_W e^{-2c'\|x-z\|^2/h^2}f(z)\,dz\le Ch^{-2}.
\end{equation}
Likewise, conditional on $X_1=y$, \eqref{app:eq:score-envelope} gives
\begin{equation}\label{app:eq:A-moment}
\begin{aligned}
\E A(X_1,X_2)^2&\le Ct^2b^{-4}\int_W\chi(y)^2\|\nabla K_h\{x-T_b(y)\}\|^2f(y)\,dy\\
&\le Ct^2b^{-4}h^{-6}\int e^{-c\|x-y\|^2/h^2}\,dy\le Ch^{-4}.
\end{aligned}
\end{equation}
The diagonal obeys the same estimate: since $q_b(y,y)=-s_b(y)K_b(0)/g_b(y)$ on $\supp\chi$,
\[
\E A(X_1,X_1)^2\le Ch^{-4},\qquad |\E A(X_1,X_1)|\le Ch^{-2}.
\]
We now give an explicit first-projection (Hoeffding) decomposition. Since $\E G(X_1)=0$, define
\[
H(y,z)=A(y,z)-G(z),\qquad \E_ZH(y,Z)=0,\qquad \E_YH(Y,z)=0.
\]
The first equality of conditional expectations uses $\E_ZA(y,Z)=\E G(Z)=0$, and the second uses the definition of $G$. For the off-diagonal sum,
\begin{equation}\label{app:eq:offdiag}
V_n^\circ:=\frac1{n^2}\sum_{i\ne j}A(X_i,X_j)
=\frac{n-1}{n^2}\sum_{j=1}^nG(X_j)+\frac1{n^2}\sum_{i\ne j}H(X_i,X_j).
\end{equation}
The first term has mean zero and second moment at most $\E G(X_1)^2/n$. The kernel $H$ is degenerate in both arguments. Accordingly, the expectation of $H(X_i,X_j)H(X_\ell,X_m)$ vanishes when the ordered pairs $(i,j)$ and $(\ell,m)$ have disjoint indices or share exactly one index: condition on the shared observation and integrate out the two unshared independent observations. For $i\ne j$, the only possibly nonzero cases are therefore $(i,j)=(\ell,m)$ and $(i,j)=(m,\ell)$. By Cauchy--Schwarz and $\E H(X_1,X_2)^2\le2\E A(X_1,X_2)^2+2\E G(X_1)^2\le Ch^{-4}$,
\[
\E\left\{\frac1{n^2}\sum_{i\ne j}H(X_i,X_j)\right\}^2
\le\frac{2n(n-1)}{n^4}\E H(X_1,X_2)^2\le\frac{C}{n^2h^4}.
\]
It follows from $(u+v)^2\le2(u^2+v^2)$ that
\[
\E(V_n^\circ)^2\le C\left(\frac1{nh^2}+\frac1{n^2h^4}\right).
\]
For the diagonal term $V_n^\triangle=n^{-2}\sum_iA(X_i,X_i)$, Jensen's inequality (without assuming independence from $V_n^\circ$) gives
\[
\E(V_n^\triangle)^2\le\frac1{n^2}\E A(X_1,X_1)^2\le\frac{C}{n^2h^4},\qquad
|\E V_n^\triangle|\le\frac{C}{nh^2}.
\]
Since $V_n=V_n^\circ+V_n^\triangle$ and $\E V_n^\circ=0$, the two bounds in \eqref{app:eq:hoeffding-bound} follow. Finally, Tonelli's theorem integrates the pointwise second-moment bound over the fixed rectangle $D$; the mean bound likewise yields $\|\E V_n\|_{2,D}\le C_D/(nh^2)$.
\end{proof}

\begin{applemma}[Taylor and ratio remainders]\label{app:lem:remainders}
Assume (A1)--(A4) and $h^2\log n\to0$. For every $x\in D$,
\begin{equation}\label{app:eq:taylor}
\fAll(x)=\fOr(x)+V_n(x)+E_{1,n}(x)+E_{2,n}(x),
\end{equation}
where $E_{1,n}$ is the linear score-ratio remainder and $E_{2,n}$ contains both the quadratic kernel Taylor remainder and the localization remainder, as defined below. For each fixed $M>0$ and $\ell=1,2$,
\begin{equation}\label{app:eq:remainders}
\sup_{x\in D}\E|E_{\ell,n}(x)|^2\le\frac{C_M}{n^2h^6}+o(n^{-M}),\qquad
\E\int_D|E_{\ell,n}(x)|^2\,dx\le\frac{C_{M,D}}{n^2h^6}+o(n^{-M}).
\end{equation}
\end{applemma}
\begin{proof}
Fix $D\con U_0\con U_1\con\operatorname{int}(W)$ and $\chi\in C_c^\infty(U_1)$ with $0\le\chi\le1$ and $\chi=1$ on $U_0$. Write $d_i=t\widehat s_b(X_i)$, $d_i^\circ=ts_b(X_i)$, and $\delta_i=\widehat s_b(X_i)-s_b(X_i)$. Define
\[
R_n(x)=\frac1n\sum_{i=1}^n[1-\chi(X_i)]\big\{K_h(x-X_i-d_i)-K_h(x-X_i-d_i^\circ)\big\}.
\]
Taylor's formula, together with $\delta_i=n^{-1}\sum_jq_b(X_i,X_j)+r_i$ from Lemma E.1, gives the exact identity \eqref{app:eq:taylor}, where
\[
\begin{aligned}
E_{1,n}(x)&=-\frac tn\sum_i\chi(X_i)\nabla K_h\{x-T_b(X_i)\}^{\mathsf T}r_i,\\
E_{2,n}(x)&=\frac{t^2}{n}\sum_i\chi(X_i)\int_0^1(1-v)\delta_i^{\mathsf T}D^2K_h\{x-T_b(X_i)-vt\delta_i\}\delta_i\,dv+R_n(x).
\end{aligned}
\]
Fix $M>0$, choose $B>M+2$, and let $G=G_{n,B}$ be the event in Lemma C.1. On $G$, uniformly for $y\in W$, $\|t\widehat s_b(y)\|+\|ts_b(y)\|\le Cb$. Since $b=h/\sqrt2$, the Gaussian derivative estimates imply, with $Q_h(w)=\exp\{-c\|w\|^2/h^2\}$,
\[
\begin{gathered}
\|\nabla K_h\{x-T_b(y)\}\|\le Ch^{-3}Q_h(x-y),\\
\sup_{0\le v\le1}\|D^2K_h\{x-T_b(y)-vt\delta_i\}\|\le Ch^{-4}Q_h(x-y)
\end{gathered}
\]
when $y=X_i\in\supp\chi$, uniformly for $x\in D$. Moreover, $\sup_{x\in D}\int_{U_1}Q_h(x-y)^2\,dy\le Ch^2$. Using $|n^{-1}\sum_i a_i|^2\le n^{-1}\sum_i|a_i|^2$ and the conditional moment bounds of Lemma E.1, we obtain, uniformly for $x\in D$,
\[
\begin{aligned}
\E\{|E_{1,n}(x)|^2\indic_G\}&\le Ct^2h^{-6}h^2(n^2b^6)^{-1}\le\frac{C}{n^2h^6},\\
\E\{|E_{2,n}(x)-R_n(x)|^2\indic_G\}&\le Ct^4h^{-8}h^2(n^2b^8)^{-1}\le\frac{C}{n^2h^6}.
\end{aligned}
\]
Because $\dist(D,W\setminus U_0)>0$ and $1-\chi$ vanishes on $U_0$, on $G$,
\[
\sup_{x\in D}|R_n(x)|\le Ch^{-2}e^{-c/h^2}.
\]
The condition $h^2\log n\to0$ ensures that $h^{-4}e^{-2c/h^2}=o(n^{-M})$ for every fixed $M>0$. Consequently,
\[
\sup_{x\in D}\E\{|E_{2,n}(x)|^2\indic_G\}\le\frac{C}{n^2h^6}+o(n^{-M}).
\]
It remains to control $G^c$. Let $L=\diam(W)$. Since the empirical and population shifts are Gaussian-weighted averages of vectors in $W-y$, $\|t\widehat s_b(y)\|,\|ts_b(y)\|\le L$ for every sample and $y\in W$. Thus $\|\delta_i\|\le2L/t\le Cb^{-2}$. The deterministic bounds $\inf_Wg_b\ge c_0>0$ and $\sup_W\|s_b\|\le Cb^{-1}$, from Lemma C.1, give $\sup_{y,z\in W}\|q_b(y,z)\|\le Cb^{-3}$; hence $\|r_i\|\le Cb^{-3}$ by the exact score decomposition. Using the global Gaussian derivative and kernel envelopes in the formulas above gives
\[
\sup_{x\in D}|E_{1,n}(x)|\le Ch^{-4},\qquad
\sup_{x\in D}|E_{2,n}(x)|\le Ch^{-4}
\]
on every sample outcome. Therefore, for $\ell=1,2$,
\[
\sup_{x\in D}\E\{|E_{\ell,n}(x)|^2\indic_{G^c}\}\le Ch^{-8}\Prb(G^c)=O(h^{-8}n^{-B})=o(n^{-M}),
\]
since (A4) implies $h^{-8}=O(n)$ and $B>M+2$. Combining the two events proves the pointwise bound in \eqref{app:eq:remainders}; its integrated version follows from Tonelli's theorem and $|D|<\infty$.
\end{proof}
\section{Proofs of the main assertions}\label{app:sec6}
\begin{proof}[Proof of Theorem~\ref{app:thm:main}]
We first establish the bias, variance, and MISE bounds for $\fAll$. Its representation in terms of the empirical score facilitates the analysis through Lemmas D.1, 5.2, and 5.3. We then use Lemma C.2 to transfer these results to NSKIE.

\textit{Bias expansion \eqref{app:eq:bias}.} Taking expectations in the decomposition \eqref{app:eq:taylor} from Lemma E.3, the oracle expansion \eqref{app:eq:oracle-bias} in Lemma D.1 gives $\E\fOr(x)=f(x)+h^4B_f(x)+O(h^6)$ uniformly on $D$. By Lemma E.2, $|\E V_n(x)|\le C/(nh^2)$, while Cauchy--Schwarz and Lemma E.3 imply $|\E E_{\ell,n}(x)|\le C/(nh^3)+o(n^{-M})$ for $\ell=1,2$, with the exceptional-event exponent chosen sufficiently large. Thus
\begin{equation}\label{app:eq:proof-bias}
\sup_{x\in D}|\E\fAll(x)-f(x)-h^4B_f(x)|
\le C\left(h^6+\frac1{nh^2}+\frac1{nh^3}\right)+o(n^{-M}).
\end{equation}
Under (A4), $h\to0$ and $nh^8/\log n\to\infty$. In particular, $nh^6\to\infty$ and $nh^7\to\infty$, so every term on the right-hand side is $o(h^4)$. This proves the full-data version of \eqref{app:eq:bias}.

\textit{Variance bound \eqref{app:eq:variance}.} Centering the four terms in \eqref{app:eq:taylor} and using the squared-sum inequality, we obtain
\[
\Var\{\fAll(x)\}\le4\Var\{\fOr(x)\}+C\E V_n(x)^2
+C\sum_{\ell=1}^2\E E_{\ell,n}(x)^2.
\]
The oracle variance bound \eqref{app:eq:oracle-variance} of Lemma D.1, the two-index V-statistic bound \eqref{app:eq:hoeffding-bound} of Lemma E.2, and the remainder bound \eqref{app:eq:remainders} of Lemma E.3 therefore give, uniformly for $x\in D$,
\[
\Var\{\fAll(x)\}\le C\left\{\frac1{nh^2}+\frac1{n^2h^6}\right\}
=O\big((nh^2)^{-1}\big),
\]
since $(n^2h^6)^{-1}/(nh^2)^{-1}=(nh^4)^{-1}\to0$ under (A4). This proves the full-data version of \eqref{app:eq:variance}.

\textit{MISE upper bound \eqref{app:eq:mise}.} By the decomposition \eqref{app:eq:taylor}, the oracle bias and variance bounds of Lemma D.1, and the second-moment bounds of Lemmas E.2 and 5.3, the inequality $(a+b+c+d)^2\le4(a^2+b^2+c^2+d^2)$ gives, uniformly on $D$,
\begin{align}
\E\{\fAll(x)-f(x)\}^2&\le C\left(h^8+\frac1{nh^2}+\frac1{n^2h^4}+\frac1{n^2h^6}\right)\label{app:eqtag38}\\
&\le C\left(h^8+\frac1{nh^2}+\frac1{n^2h^6}\right).\label{app:eqtag39}
\end{align}
Tonelli's theorem and the fixed finite area of $D$ give
\[
\MISE_D(\fAll)=\int_D\E\{\fAll(x)-f(x)\}^2\,dx
\le C_D\left(h^8+\frac1{nh^2}+\frac1{n^2h^6}\right).
\]
This establishes the full-data version of \eqref{app:eq:mise}.

\textit{Transfer to NSKIE.} Set $\Delta_n(x)=\fS(x)-\fAll(x)$. Under (A1)--(A5), Lemma C.2 establishes, for each fixed $M>0$, a sufficiently strong nearest-neighbor approximation such that
\[
\sup_{x\in D}\E|\Delta_n(x)|^2=o(n^{-M}),\qquad
\E\|\Delta_n\|_{2,D}^2=o(n^{-M}).
\]
By Cauchy--Schwarz, $\sup_{x\in D}|\E\Delta_n(x)|\le\{\sup_{x\in D}\E|\Delta_n(x)|^2\}^{1/2}$; thus the approximation does not affect the $h^4$ bias coefficient. Likewise, the inequalities
\[
\begin{aligned}
\Var\{\fS(x)\}&\le2\Var\{\fAll(x)\}+2\E|\Delta_n(x)|^2,\\
\MISE_D(\fS)&\le2\MISE_D(\fAll)+2\E\|\Delta_n\|_{2,D}^2
\end{aligned}
\]
transfer the corresponding variance and MISE bounds. Hence \eqref{app:eq:bias}, \eqref{app:eq:variance}, and \eqref{app:eq:mise} hold for $\fS$.

\textit{Fourth-order bias coefficient \eqref{app:eq:Bf}.} The explicit formula for $B_f$ was derived in Lemma D.1, by expanding the density under the population sharpening transformation and then applying Gaussian convolution. This completes the proof.
\end{proof}

\begin{proof}[Proof of Corollary~\ref{app:cor:kde}]
For the classical Gaussian KDE expansion, for $x\in D$ the Gaussian convolution expansion is $\E\widehat f^K_a(x)-f(x)=(a^2/2)\Delta f(x)+O(a^4)$ uniformly. Independence gives $\Var\{\widehat f^K_a(x)\}=n^{-1}\{(K_a^2*f)(x)-(K_a*f)(x)^2\}$, and $\int_{\R^2}K_a(v)^2\,dv=(4\pi a^2)^{-1}$. Integrating over $D$ establishes \eqref{app:eq:kde-mise}. Under \eqref{app:eq:kde-cond}, the coefficients of $a^4$ and $(na^2)^{-1}$ are strictly positive. Balancing these terms yields $a_*\asymp n^{-1/6}$ and rate $n^{-2/3}$. Theorem B.1 supplies the numerator $O(n^{-4/5})$, giving \eqref{app:eq:ratio}.
\end{proof}

\section{Computational efficiency of NSKIE}\label{app:sec7}
We compare the computational cost of NSKIE with direct full-data Gaussian sharpening, following the data-sharpening framework of \citet{choi1999miscellanea}. The comparison concerns the cost of constructing the $n$ sharpened observations; evaluation of the final KDE is considered separately.

The full-data estimator $\fAll$ uses all $n$ observations to compute each sharpening displacement, requiring $\Theta(n^2)$ kernel interactions under direct all-pairs computation. NSKIE uses only the $k$ nearest neighbors. The following result accounts for the cost of identifying these neighbors exactly.

Let $T_{\mathrm{NS}}(n,k)$ denote the number of elementary operations required to construct the $n$ sharpened observations using the exact grid-based NSKIE algorithm described below, and let $T_{\mathrm{all}}(n)$ denote the corresponding cost of direct all-pairs full-data Gaussian sharpening. Both costs are measured under a unit-cost arithmetic and comparison model in which distance, kernel-weight, coordinate, and cell-index calculations take constant time; exact selection of the $k$ nearest candidates is performed in linear time. The comparison is for the sharpening stage, before evaluation of the final KDE.
\begin{apptheorem}[Computational complexity of NSKIE]\label{app:thm:complexity}
Under (A1)--(A3), suppose
\begin{equation}\label{app:eq:complexity-assumptions}
\frac{k}{\log n}\to\infty,\qquad \frac{k}{n}\to0.
\end{equation}
There exists an exact implementation of NSKIE using $O(n)$ auxiliary storage whose expected sharpening complexity satisfies
\begin{equation}\label{app:eq:complexity}
\E T_{\mathrm{NS}}(n,k)=O(n\log n+nk).
\end{equation}
By comparison, direct full-data Gaussian sharpening requires
\begin{equation}\label{app:eq:full-complexity}
T_{\mathrm{all}}(n)=\Theta(n^2).
\end{equation}
Consequently,
\begin{equation}\label{app:eq:relative-complexity}
\frac{\E T_{\mathrm{NS}}(n,k)}{T_{\mathrm{all}}(n)}
=O\left(\frac{\log n}{n}+\frac{k}{n}\right)\to0.
\end{equation}
\end{apptheorem}
\begin{proof}
Let $c_f$ and $C_f$ be the density bounds in (A3). Partition $W$ into square grid cells of side length $r_n=A\sqrt{k/n}$, where $A\ge\sqrt{16/(\pi c_f)}$ is fixed. Sorting observations by cell index takes $O(n\log n)$ operations and $O(n)$ auxiliary storage. The grid can be stored as an indexed list of occupied cells, avoiding allocation of a dense array.

For each $X_i$, retrieve the observations in its cell and the eight adjacent cells. The expected number of candidates, conditional on $X_i=x$, is at most $1+9C_f(n-1)r_n^2=O(k)$ uniformly in $x\in W$. Moreover, because $r_n\to0$ and a radius-$r_n$ disk centered at any $x\in W$ has intersection with $W$ of area at least $\pi r_n^2/4$, uniformly for $x\in W$,
\[
\Prb\{\|X_j-x\|<r_n\mid X_i=x\}\ge\frac{\pi c_fr_n^2}{4}\ge\frac{4k}{n}
\]
for $j\ne i$ and all sufficiently large $n$. Thus, conditional on $X_i=x$, the number of other observations within distance $r_n$ is binomial with mean at least $3k$. A Chernoff bound gives
\[
\sup_{x\in W}\Prb\{M_i<k-1\mid X_i=x\}\le e^{-ck}
\]
for some $c>0$.

Whenever $M_i\ge k-1$, all the required neighbors lie among the retrieved candidates and can be selected in $O(k)$ expected work (and $O(N_i)$ worst-case work for $N_i$ candidates) using linear-time order-statistic selection followed by a scan, including deterministic tie-breaking. Otherwise, a full scan and linear-time selection among all $n$ observations are performed. Including $X_i$ explicitly, this procedure returns the exact $k$ nearest neighbors on every sample outcome.

The expected work per observation is therefore $O(k+ne^{-ck})$. Summing over all observations and including preprocessing gives
\[
\E T_{\mathrm{NS}}(n,k)\le C\{n\log n+nk+n^2e^{-ck}\}.
\]
Since $k/\log n\to\infty$, the last term is $o(n)$, proving \eqref{app:eq:complexity}. Direct full-data sharpening evaluates $n$ Gaussian-weighted interactions for each of the $n$ observations, giving \eqref{app:eq:full-complexity}. Equation \eqref{app:eq:relative-complexity} follows immediately.
\end{proof}
\begin{remarkstar}[Sharpening cost versus total cost]
Theorem~\ref{app:thm:complexity} counts the construction of the sharpened observations. If the resulting Gaussian KDE is evaluated by direct summation at $m$ locations, that common second stage requires $\Theta(nm)$ further kernel evaluations for both NSKIE and full-data sharpening. Thus the expected complete cost of NSKIE is $O(n\log n+nk+nm)$, compared with $\Theta(n^2+nm)$ for direct full-data sharpening and evaluation. In particular, the ratio of these total costs tends to zero when $k=o(n)$ and $m=o(n)$ under the hypotheses of the theorem; for $m\asymp n$, direct evaluation remains quadratic for both methods. 
\end{remarkstar}
\begin{remarkstar}[Fixed-fraction neighborhoods]
If $k=\lceil cn\rceil$ for a fixed $0<c<1$, then (A5) holds whenever $h^2\log n\to0$. In particular, for $h\asymp n^{-1/10}$, NSKIE retains the $O(n^{-4/5})$ MISE bound and the statistical equivalence to full-data sharpening established by Lemma C.2. However, the $nk$ Gaussian-weighted interactions require $\Theta(n^2)$ operations under direct summation. Thus, a fixed-fraction neighborhood can reduce the number of kernel interactions but does not improve the quadratic asymptotic complexity of direct full-data sharpening.
\end{remarkstar}

\section{Evaluation-point correction and exact scope}\label{app:sec8}
We show that an evaluation-point boundary correction preserves the interior asymptotic properties of NSKIE. The correction is applied only to the final density estimate, leaving the sharpening displacements unchanged.

Let $\Phi$ denote the standard normal cumulative distribution function. Define
\begin{equation}\label{app:eq:edge-factor}
\begin{gathered}
e_h(x)=\int_W K_h(x-y)\,dy
=\prod_{j=1}^2\left\{\Phi\left(\frac{L_j-x_j}{h}\right)-\Phi\left(-\frac{x_j}{h}\right)\right\},\\
\widehat f^V_{S,h,k}(x)=\frac{\widehat f^S_{h,k}(x)}{e_h(x)}.
\end{gathered}
\end{equation}
Fix $D\con\operatorname{int}(W)$ and let $\delta_D=\dist(D,\partial W)>0$. Gaussian tail bounds imply
\[
\eta_h:=\sup_{x\in D}|e_h(x)^{-1}-1|\le C\exp\left(-\frac{\delta_D^2}{2h^2}\right)
\]
for sufficiently small $h$. In particular, $\eta_h=o(h^m)$ for every fixed $m>0$.

Since $f$ and $B_f$ are bounded on $D$, Theorem B.1 gives
\[
\begin{aligned}
&\sup_{x\in D}|\E\widehat f^V_{S,h,k}(x)-f(x)-h^4B_f(x)|\\
&\quad\le (1+\eta_h)\sup_{x\in D}|\E\fS(x)-f(x)-h^4B_f(x)|+C\eta_h=o(h^4).
\end{aligned}
\]
Moreover, since $e_h(x)$ is deterministic,
\[
\Var\{\widehat f^V_{S,h,k}(x)\}=e_h(x)^{-2}\Var\{\fS(x)\},
\]
so the uniform variance bound remains $O((nh^2)^{-1})$.

Finally, using
\[
\widehat f^V_{S,h,k}-f=e_h^{-1}(\widehat f^S_{h,k}-f)+(e_h^{-1}-1)f
\]
and the squared-sum inequality yields
\[
\begin{aligned}
\MISE_D(\widehat f^V_{S,h,k})
&\le2(1+\eta_h)^2\MISE_D(\fS)+2\eta_h^2\int_D f(x)^2\,dx\\
&\le C_D\left(h^8+\frac1{nh^2}+\frac1{n^2h^6}\right).
\end{aligned}
\]
Thus, all conclusions of Theorem B.1 remain valid for the evaluation-point-corrected estimator on $D$. These results do not extend uniformly to the boundary $\partial W$ or to corrections applied during sharpening.

\section{Additional results of the intensity estimation study}\label{app:sec9}\label{app:sec:est-extra}
\begin{figure}[!htbp]
    \centering
    \includegraphics[width=0.8\linewidth]{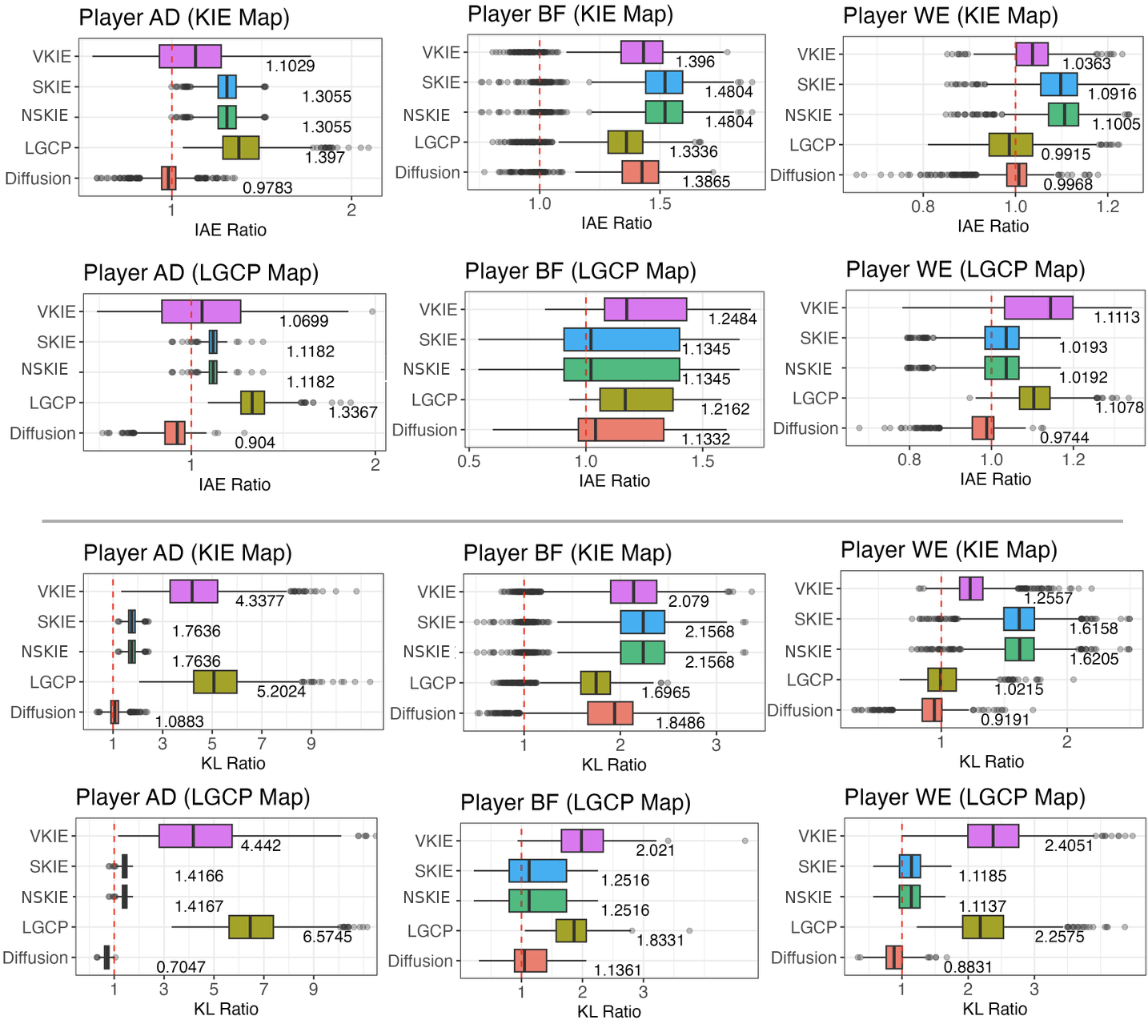}
    \caption{Comparison of intensity estimators: IAE ratio (top two rows) and KL ratio (bottom two rows). Numbers adjacent to the boxplots are the means.}
    \label{app:fig:sim_int_extra}
\end{figure}

Figure~\ref{app:fig:sim_int_extra} completes the comparison of intensity estimators in Section~\ref{sec:sim-est}, whose Figure~\ref{fig:sim_int} shows the ISE ratio. It shows the IAE and KL ratios, each defined as the measure of KIE divided by that of the alternative estimator, over the same realizations.

\section{Additional results of the perturbation tests}\label{app:sec10}\label{app:sec:t5-kie}
Table~\ref{app:tab:t5-kie} reports the rejection rates of the tests under perturbations of the KIE maps; Table~\ref{tab:t5} reports those for the LGCP maps. The noise distributions and the values of $\sigma^2$ are the same.

\begin{table}[!htbp]
\centering
\footnotesize
\setlength{\tabcolsep}{4pt}
\renewcommand{\arraystretch}{1.02}
\caption{Rejection rates under perturbations of the KIE maps. Each cell reports AD\,$|$\,BF\,$|$\,WE; the best rate in each row and player is in bold.}
\label{app:tab:t5-kie}
\begin{adjustbox}{max width=\linewidth}
\begin{tabular}{@{}llcccc@{}}
\toprule
\textbf{Map} & \textbf{$\sigma^2$}
& \textbf{KS} & \textbf{KSP} & \textbf{DKSP} & \textbf{NESTS} \\
\midrule
\multirow{5}{*}{\shortstack[l]{KIE\\H-Gau}}
& 0.001 & \trio{.70}{.17}{.08} & \trio{.75}{.19}{.11} & \trio{.66}{.16}{.26} & \trio{\best{.99}}{\best{.94}}{\best{.80}} \\
& 0.01 & \trio{\best{1}}{.70}{.37} & \trio{\best{1}}{.92}{.75} & \trio{\best{1}}{.76}{.95} & \trio{\best{1}}{\best{1}}{\best{1}} \\
& 0.025 & \trio{\best{1}}{.95}{.68} & \trio{\best{1}}{\best{1}}{.96} & \trio{\best{1}}{.97}{\best{1}} & \trio{\best{1}}{\best{1}}{\best{1}} \\
& 0.05 & \trio{\best{1}}{\best{1}}{.90} & \trio{\best{1}}{\best{1}}{\best{1}} & \trio{\best{1}}{\best{1}}{\best{1}} & \trio{\best{1}}{\best{1}}{\best{1}} \\
& 0.075 & \trio{\best{1}}{\best{1}}{.97} & \trio{\best{1}}{\best{1}}{\best{1}} & \trio{\best{1}}{\best{1}}{\best{1}} & \trio{\best{1}}{\best{1}}{\best{1}} \\
\cmidrule(lr){1-6}
\multirow{5}{*}{\shortstack[l]{KIE\\LogN}}
& 0.05 & \trio{.86}{.13}{.13} & \trio{.92}{.19}{.16} & \trio{.81}{.21}{.35} & \trio{\best{1}}{\best{.99}}{\best{.89}} \\
& 0.5 & \trio{.97}{.27}{.09} & \trio{.99}{.37}{.17} & \trio{.88}{.29}{.48} & \trio{\best{1}}{\best{1}}{\best{.95}} \\
& 1 & \trio{\best{1}}{.39}{.23} & \trio{\best{1}}{.50}{.34} & \trio{\best{1}}{.43}{.62} & \trio{\best{1}}{\best{1}}{\best{1}} \\
& 1.25 & \trio{\best{1}}{.46}{.20} & \trio{\best{1}}{.66}{.38} & \trio{\best{1}}{.57}{.81} & \trio{\best{1}}{\best{1}}{\best{1}} \\
& 2 & \trio{\best{1}}{.77}{.35} & \trio{\best{1}}{.91}{.71} & \trio{\best{1}}{.77}{.98} & \trio{\best{1}}{\best{1}}{\best{1}} \\
\bottomrule
\end{tabular}
\end{adjustbox}
\end{table}

\section{Additional results of the sensitivity analysis}\label{app:sec11}\label{app:sec:sens-tables}
This appendix gives the details of the sensitivity analysis summarized in Section~\ref{sec:sensitivity}. NESTS depends on three parameters: the number of nearest neighbors $k$ in NSKIE, the bandwidth $h$, and the number of permutations $B$. In the main analyses, $h$ is selected by the LSCV of Section~\ref{NSKIE}, $k$ is fixed for each intensity map ($k=0.1n$ for the two WE maps and the AD LGCP map, and $k=0.5n$ for the other three maps), and $B=499$; the NBA application uses $k=0.5n$. Scenario names and maps follow the testing simulations of Section~\ref{sim}.

\subsection{Number of nearest neighbors in NSKIE}

\begin{figure}[!htbp]
    \centering
    \includegraphics[width=\linewidth]{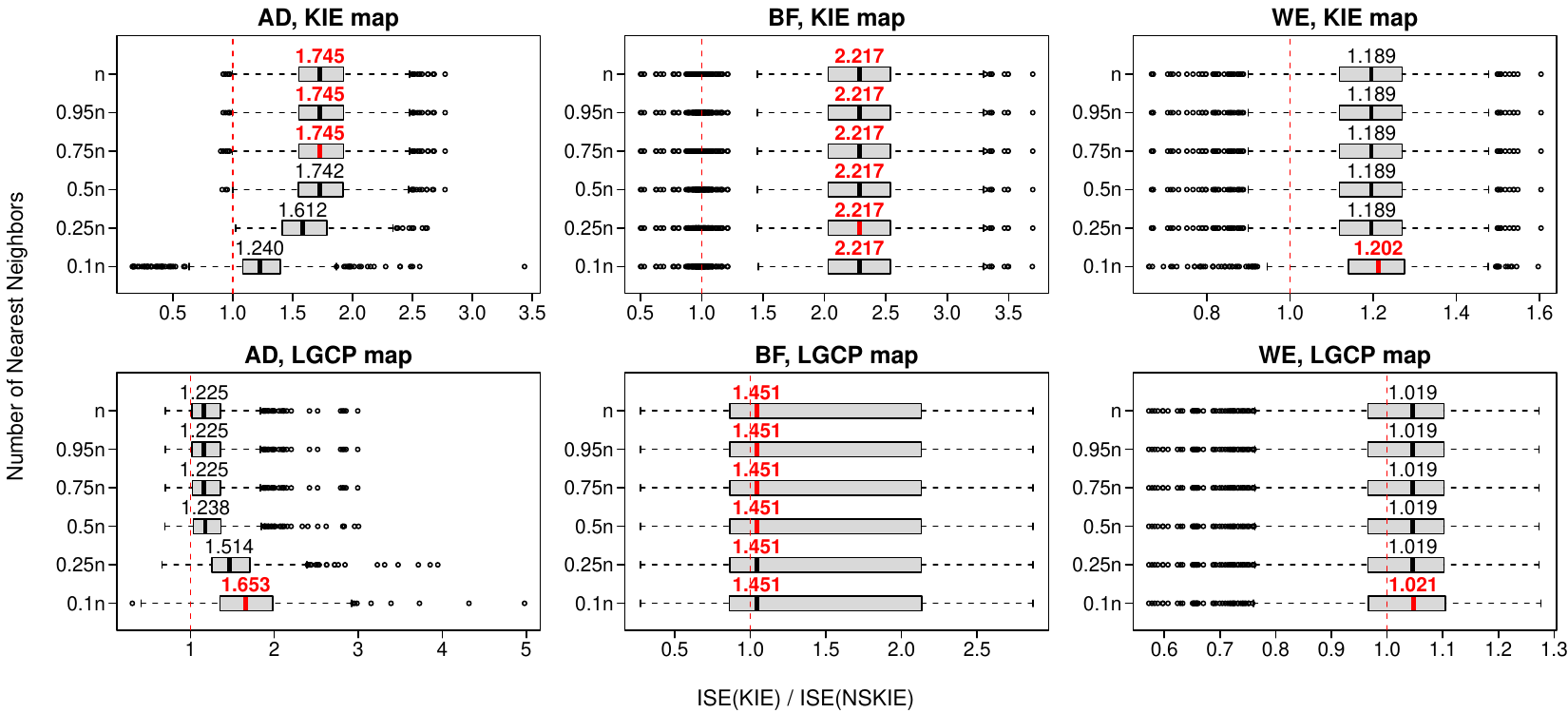}
    \caption{ISE Ratio over $1000$ realizations from each intensity map, for numbers of nearest neighbors $k$. Numbers above the boxes are means; the largest mean in each panel is shown in red, and the red line marks the largest median.}
    \label{app:fig:sen-k}
\end{figure}

For each intensity map in Figure~\ref{fig:combined_intensity_maps}, we generated $1000$ patterns of $n=600$ points and estimated each by NSKIE with $k\in\{0.1n,\allowbreak 0.25n,\allowbreak 0.5n,\allowbreak 0.75n,\allowbreak 0.95n,\allowbreak n\}$, reselecting the LSCV bandwidth for each $k$. Figure~\ref{app:fig:sen-k} shows the ratio $\mathrm{ISE}(\mathrm{KIE})/\mathrm{ISE}(\mathrm{NSKIE})$, where values above one favor NSKIE. The mean ratio exceeds one for every map and every $k$, so NSKIE improves on KIE on average regardless of $k$. The choice of $k$ is immaterial for BF, and for WE the smallest $k$ gives a slightly lower ISE. For AD, the mean ratio on the KIE map rises from $1.240$ at $k=0.1n$ to $1.742$ at $k=0.5n$ and $1.745$ for $k\ge0.75n$, whereas on the LGCP map it falls from $1.653$ at $k=0.1n$ to $1.225$ for $k\ge0.75n$.

Restricting sharpening to $k$ neighbors matters only where more than $k$ points lie within the effective range of the pilot kernel: mainly near the basket for AD, and hardly for the flatter BF and WE patterns. There, a smaller $k$ shortens the sharpening shift. The full shift corrects the underestimated peak of the smooth KIE map, whereas on the LGCP map, which varies on smaller scales, sharpening reduces bias less relative to the variance it adds, so a shorter shift is preferable. Thus $k$ matters mainly for strongly concentrated patterns: $k\ge0.5n$ is never more than $0.003$ below full sharpening in mean ratio, and a small $k$ can be markedly better (AD, LGCP map). These results support our default values of $k$.

\subsection{Bandwidth and number of nearest neighbors in NESTS}

We ran NESTS with $B=299$, $k\in\{0.1n,0.5n,0.95n\}$ and bandwidths $0.75\,\hat h(k)$, $\hat h(k)$ and $1.25\,\hat h(k)$, where $\hat h(k)$ is the pooled LSCV bandwidth for that $k$, under $H_0$ on the three players' LGCP maps ($200$ tests each) and under four alternatives with intermediate power ($100$ tests each): $\mathrm{AD}_2$, $\mathrm{WE}_2$ and $\mathrm{WE}_4$ on the KIE maps (Table~\ref{tab:t3t4}) and the log-normal perturbation with $\sigma^2=0.05$ of the WE LGCP map (Table~\ref{tab:t5}). Table~\ref{app:tab:sen-hk} reports the rejection rates. The empirical Type I error rates stay close to $0.05$, and power is insensitive to $k$. The bandwidth multiplier changes power by at most $0.05$, except for $\mathrm{WE}_2$, a $50\%$ reduction of WE's central region, where power increases with the bandwidth for every $k$: for a moderate change over a broad region, extra smoothing reduces the variability of the estimated surfaces faster than it attenuates their difference. We therefore retain $\hat h$ for the NBA application.

\begin{table}[!htbp]
\centering
\footnotesize
\setlength{\tabcolsep}{3.5pt}
\caption{Rejection rates of NESTS at level $0.05$ for different $k$ and the bandwidth.}
\label{app:tab:sen-hk}
\begin{adjustbox}{max width=\linewidth}
\begin{tabular}{@{}llccccccccc@{}}
\toprule
 & & \multicolumn{3}{c}{$k=0.1n$} & \multicolumn{3}{c}{$k=0.5n$} & \multicolumn{3}{c}{$k=0.95n$} \\
\cmidrule(lr){3-5} \cmidrule(lr){6-8} \cmidrule(l){9-11}
Scenario & Map & $0.75\hat h$ & $\hat h$ & $1.25\hat h$ & $0.75\hat h$ & $\hat h$ & $1.25\hat h$ & $0.75\hat h$ & $\hat h$ & $1.25\hat h$ \\
\midrule
\multicolumn{11}{@{}l}{\textit{Type I error}} \\
\quad AD & LGCP & 0.050 & 0.050 & 0.045 & 0.050 & 0.060 & 0.050 & 0.050 & 0.055 & 0.055 \\
\quad BF & LGCP & 0.040 & 0.030 & 0.030 & 0.045 & 0.030 & 0.025 & 0.045 & 0.030 & 0.025 \\
\quad WE & LGCP & 0.045 & 0.045 & 0.035 & 0.045 & 0.045 & 0.035 & 0.045 & 0.045 & 0.035 \\
\multicolumn{11}{@{}l}{\textit{Power}} \\
\quad Variation, $\mathrm{AD}_2$ & KIE & 0.91 & 0.92 & \textbf{0.93} & \textbf{0.93} & 0.92 & 0.92 & \textbf{0.93} & 0.92 & 0.92 \\
\quad Variation, $\mathrm{WE}_2$ & KIE & 0.29 & 0.38 & \textbf{0.49} & 0.31 & 0.40 & 0.47 & 0.31 & 0.40 & 0.47 \\
\quad Translation, $\mathrm{WE}_4$ & KIE & 0.72 & 0.73 & 0.75 & 0.74 & 0.74 & \textbf{0.77} & 0.74 & 0.74 & \textbf{0.77} \\
\quad LogN noise, WE, $\sigma^2=0.05$ & LGCP & 0.69 & 0.68 & \textbf{0.73} & 0.71 & 0.72 & 0.71 & 0.71 & 0.72 & 0.71 \\
\bottomrule
\end{tabular}
\end{adjustbox}
\end{table}

\subsection{Number of permutations}

With the LSCV bandwidth, $k=0.1n$ for WE and $k=0.5n$ for the other maps, we varied $B\in\{99,299,499,699\}$. Table~\ref{app:tab:sen-B} reports the Type I error on the LGCP maps ($300$ tests per player) and the power for six alternatives ($100$ tests each). For $B\ge299$, the rejection rates differ by at most $0.04$ in every scenario, and the empirical Type I error rates ($0.033$ to $0.063$) are close to $0.05$. With $B=99$, the test is conservative (Type I error rates $0.013$ to $0.030$) and loses power, for example $0.85$ against $0.92$ for $\mathrm{AD}_2$. Hence $B=299$ suffices, and $B=499$, used in the main simulations, gives results indistinguishable from $B=699$.

\begin{table}[!htbp]
\centering
\footnotesize
\setlength{\tabcolsep}{5pt}
\caption{Rejection rates of NESTS at level $0.05$ for different numbers of permutations $B$.}
\label{app:tab:sen-B}
\begin{adjustbox}{max width=\linewidth}
\begin{tabular}{@{}llcccc@{}}
\toprule
Scenario & Map & $B=99$ & $B=299$ & $B=499$ & $B=699$ \\
\midrule
\multicolumn{6}{@{}l}{\textit{Type I error}} \\
\quad AD & LGCP & 0.013 & 0.040 & 0.043 & 0.037 \\
\quad BF & LGCP & 0.023 & 0.063 & 0.060 & 0.060 \\
\quad WE & LGCP & 0.030 & 0.033 & 0.033 & 0.033 \\
\multicolumn{6}{@{}l}{\textit{Power}} \\
\quad Variation, $\mathrm{AD}_1$ & KIE & 0.02 & \textbf{0.06} & \textbf{0.06} & \textbf{0.06} \\
\quad Variation, $\mathrm{AD}_2$ & KIE & 0.85 & 0.90 & \textbf{0.92} & \textbf{0.92} \\
\quad Variation, $\mathrm{WE}_2$ & KIE & 0.44 & \textbf{0.48} & 0.46 & 0.45 \\
\quad Translation, $\mathrm{WE}_4$ & KIE & 0.71 & \textbf{0.74} & 0.73 & 0.72 \\
\quad H-Gau noise, WE, $\sigma^2=0.001$ & LGCP & 0.54 & \textbf{0.61} & \textbf{0.61} & 0.57 \\
\quad LogN noise, WE, $\sigma^2=0.5$ & LGCP & 0.81 & \textbf{0.87} & \textbf{0.87} & 0.85 \\
\bottomrule
\end{tabular}
\end{adjustbox}
\end{table}

In summary, NESTS controls its Type I error rate under every setting considered, and its power is insensitive to $k$ and, for $B\ge299$, to $B$. The LSCV bandwidth gives power close to the best multiplier for most alternatives, and a larger bandwidth would add power for broad, moderate intensity changes.
\end{appendix}
\end{document}